\documentclass[final,5p,times,authoryear]{elsarticle}

\usepackage{array}
\newcolumntype{M}[1]{>{\centering\arraybackslash}m{#1}}

\usepackage{amssymb}
\usepackage{threeparttable}
\usepackage{makecell}
\usepackage[version=4]{mhchem} 
\usepackage{amsthm}
\usepackage{amsmath}
\usepackage{tabularx}
\usepackage{booktabs}
\usepackage{float}
\usepackage{xurl}
\usepackage[labelsep=period]{caption}
\usepackage[labelfont=bf]{caption}
\usepackage{enumitem}
\usepackage{graphicx}
\usepackage{multirow}
\usepackage{makecell}
\usepackage{xcolor}
\usepackage{longtable}
\usepackage{afterpage} 
\usepackage{tikz}
\usetikzlibrary{arrows.meta,positioning,shapes.geometric,fit}
\usepackage[hidelinks]{hyperref}

\journal{}

\makeatletter
\def\ps@pprintTitle{%
   \let\@oddhead\@empty
   \let\@evenhead\@empty
   \let\@oddfoot\@empty
   \let\@evenfoot\@oddfoot
}
\makeatother

\AtBeginDocument{
\setlength{\abovedisplayskip}{6pt plus 2pt minus 2pt}
\setlength{\belowdisplayskip}{6pt plus 2pt minus 2pt}
\setlength{\abovedisplayshortskip}{3pt plus 2pt}
\setlength{\belowdisplayshortskip}{3pt plus 2pt}
}

\begin{document}

\begin{frontmatter}



\title{Designing real-time Koopman-based predictive control from nonlinear distributed-parameter models: Application to ethanol steam reforming}


\author[first,second]{Mateo Arcila-Osorio}
\ead{mateo.arcila@upc.edu}

\author[first,second]{Carlos Ocampo-Martinez}
\ead{carlos.ocampo@upc.edu}

\author[third]{Richard D. Braatz}
\ead{braatz@mit.edu}

\affiliation[first]{organization={Automatic Control Department, Universitat
Politècnica de Catalunya - BarcelonaTech (UPC)},
city={08028 Barcelona},
country={Spain}}

\affiliation[second]{organization={Institut de Robòtica i Informàtica Industrial, CSIC-UPC},
city={08028 Barcelona},
country={Spain}}

\affiliation[third]
{organization=
{Department of Chemical Engineering},
addressline={Massachusetts Institute of Technology (MIT)}, 
postcode={MA 02139}, 
city={Cambridge},
country={USA}}

\cortext[cor]{Corresponding author: mateo.arcila@upc.edu, +34 93 401 5752}

\begin{abstract}
Nonlinear distributed-parameter models provide detailed dynamics but are usually computationally expensive to use directly in online predictive control. This paper develops a systematic end-to-end methodology that translates such models into output-feedback predictive controllers whose online optimization reduces to a convex quadratic program (QP). A filter-wrapper procedure selects physically interpretable control-oriented descriptors using dynamic prediction, measured-output reconstruction, recovery of relevant quantities and reconstructability from input-output histories. A Koopman-based predictor is learned from the selected descriptors through extended dynamic mode decomposition with dictionary learning (EDMD-DL). Empirical model-error characterization informs a lifted-state Kalman filter, while affine reconstruction maps support constrained control and internal monitoring of unmeasured process quantities. The effectiveness of the proposed methodology is demonstrated on ethanol steam reforming (ESR) with membrane hydrogen separation using an 800-state mechanistic simulator. Fourteen physical descriptors and 24 learned observables, together with a constant coordinate, yield a 39-dimensional predictor. On unseen test trajectories, the aggregate root-mean-square
error (RMSE) of scaled-output predictions decreases by more than 50\% relative to a global affine baseline at multiple
prediction horizons. Closed-loop simulations demonstrate hydrogen-demand tracking and recovery of unmeasured relevant variables beyond the selected physical descriptors. Across ten closed-loop scenarios, all QPs were solved
successfully, and no violations of the evaluated operating
constraints were observed in the simulated plant. On standard hardware, the maximum online computational time, including estimation and QP construction and solution, was 60.74~ms against a 2-s sampling interval. 
\end{abstract}


\end{frontmatter}

\section{Introduction}
\label{sec:introduction}
\sloppy
Nonlinear distributed-parameter models describe the coupled transport and reaction dynamics of many process systems, but their spatial discretization can produce large nonlinear models for online optimization. Translating
this description into model predictive control (MPC) requires more than
reducing the number of states: the representation must support prediction,
estimation from available measurements and evaluation of operational
constraints within the available computational time. A compact nonlinear predictor can still lead to a nonconvex
optimization problem in MPC, whereas a predictor that enables
tractable optimization may omit information needed for state
estimation or constraint evaluation. Model dimension, prediction structure and measurement availability must therefore be considered together, motivating a
control-oriented workflow in which these requirements guide modeling
decisions from the outset.

Feature selection constructs compact representations by retaining a subset
of candidate variables or engineered descriptors, preserving their
individual meaning~\citep{GuyonElisseeff2003}.
\citet{ChandrashekarSahin2014} distinguish filter, wrapper, and embedded
methods. Filters provide inexpensive statistical screening, wrappers
evaluate subsets through a downstream model, and embedded methods
incorporate selection into model fitting. Filtering reduces the candidate set, while wrapper evaluation assesses the predictive usefulness of feature subsets through the downstream learning algorithm~\citep{KohaviJohn1997}. Related two-stage strategies combine information-based ranking with
subset evaluation for multivariate statistical process control~\citep{GonzalezSanchez2010}. 
    
In process applications, variable relevance depends on the task, e.g., monitoring-oriented selection targets detection or
diagnosis~\citep{PeresFogliatto2018}, whereas soft-sensor development
seeks informative model inputs for estimating quality indicators. \citet{SunEtAl2023} proposed a causal model-inspired selection method that produced compact input subsets and improved soft-sensor prediction in two industrial applications. Likewise, \citet{ZhaoEtAl2023} integrated feature selection with reduced recurrent neural network models for distributed MPC, improving computational efficiency while
maintaining the desired closed-loop performance in a reactor-reactor-separator process.

Beyond selecting informative variables, the structure of the predictive model also determines the computational demands of MPC. Koopman-based modeling offers a framework for representing nonlinear dynamics through the evolution of observables, namely functions of the state. For an autonomous discrete-time system, the Koopman operator
maps each observable to a function that assigns to the current
state the value of that observable one time step later. This operation is linear in the observable even when the underlying state dynamics are nonlinear. Spectral formulations connect this perspective to decomposition and model reduction~\citep{Mezic2005}. Approximating the Koopman operator on finitely many observables enables matrix-based prediction of their evolution, which is exact only if their span is invariant under its action.

Extended dynamic mode decomposition (EDMD) constructs such an approximation
from paired snapshots and a prescribed dictionary, using a least-squares
fit~\citep{WilliamsEtAl2015}. The dictionary determines which nonlinear
dependencies the finite model can represent. Enriching it can improve
expressiveness, but also increases the number of fitted coefficients and
the dimension used in prediction. Dictionary learning addresses this
choice by adapting the observables to the trajectory data. \citet{LiEtAl2017} introduced EDMD with dictionary learning (EDMD-DL), while \citet{LuschEtAl2018} developed deep-learning representations that combine reconstruction with consistency of the
latent dynamics and prediction over multiple steps. A complementary route
selects lifting functions and then compresses the lifted space:
\citet{ZhangHanYin2023} used Kalman-based sparse identification for function selection and proper orthogonal decomposition (POD) for dimensionality reduction, supporting
reduced-order robust MPC of a reactor-separator process.

Control requires the effect of manipulated inputs to be identified as well
as the autonomous evolution. Dynamic mode decomposition with control
separates these contributions in data-driven state-space
identification~\citep{ProctorEtAl2016}. \citet{KordaMezic2018} connected
controlled lifted predictors to MPC, including formulations based on
input-output data. With affine prediction and output maps, a convex
quadratic objective and linear constraints lead to a quadratic program (QP), whose structure can be prepared offline. Nonlinear dependence on the original state is
represented through the lifting, while the online optimization retains this
tractable structure. Applications to distributed systems include
switched-system Koopman reduced models for PDEs~\citep{PeitzKlus2019} and
predictive control from sparse measurements and delay
coordinates~\citep{ArbabiEtAl2018}. Chemical-process applications also include an air separation unit, for which \citet{SchulzeEtAl2023ASU} combined linear latent dynamics with nonlinear decoding and exploited that structure in nonlinear MPC (NMPC).

For controlled systems, approximation depends on both the finite-dimensional truncation and the assumed input structure: exact representations may require state-dependent input maps or
richer product spaces~\citep{IacobTothSchoukens2024,Lazar2026}. Bilinear predictors capture additional state-input interactions
but generally preclude a direct single-QP MPC formulation~\citep{KordaMezic2018}. Parametric operator families provide another flexible modeling
route~\citep{GuoEtAl2025}. Input-augmented learned models retain nonlinear
state-input dependence and have been used with iterative convex
optimization for reactor-separator and biological water-treatment
processes~\citep{LiEtAl2024InputAugmented}. Control-oriented learning can target either the prediction maps
required by MPC or the resulting closed-loop performance.
A recent work addresses multistep prediction through direct
least-squares learning of condensed
mappings~\citep{WuEtAl2026Multistep}.
Alternatively, \citet{MayfrankEtAl2024} used end-to-end reinforcement
learning to refine Koopman-based predictors for tracking and
economic MPC of a stirred-tank reactor. Beyond predictive accuracy, \citet{StraesserEtAl2026Overview} review how approximation-error bounds support Koopman-based controller design with stability and performance guarantees
for the underlying nonlinear system. They also identify extending these guarantees to settings with only input-output measurements as an open challenge.

Measurement feedback connects learned prediction to real operation with partial state information. \citet{SchulzeMitsos2022} integrated delay-coordinate
encoding of measurements with full-state decoding for NMPC of a cryogenic
distillation column, providing a direct precedent for initialization and
recovery of unmeasured states. An alternative is to propagate a lifted-state
estimate and correct it with new measurements, as demonstrated
experimentally for a pasteurization unit by \citet{ValabekEtAl2026} using a
learned predictor, Kalman-filter correction and MPC. Experimental
chemical-process applications also include electrochemical carbon-dioxide
reduction, where \citet{LuoEtAl2023} used online linearization of a long short-term memory (LSTM) neural network model to construct QP-based MPC. These studies motivate the explicit consideration of measurement availability and the structure of the online prediction model.

Model mismatch and closed-loop stability are complementary considerations in Koopman-based control. Lyapunov-based Koopman MPC addresses stabilization of chemical processes~\citep{NarasingamKwon2019}, while disturbance augmentation supports offset-free formulations~\citep{SonEtAl2022}. Robust tube-based and tracking designs accommodate bounded approximation errors through feedback correction and constraint
tightening, establishing recursive feasibility under their respective assumptions~\citep{ZhangEtAl2022Tube,WangEtAl2022Tracking}. Beyond MPC, SafEDMD uses approximation-error bounds to construct feedback controllers with stabilization
guarantees~\citep{StraesserEtAl2026}.

Despite these advances, constructing a compact predictor alone does
not resolve the transition from a distributed mechanistic model to
implementable output-feedback MPC. The reduced representation must
also support initialization from available measurements, recovery
of operational quantities, and constrained optimization within the
sampling interval. Systematically addressing these requirements
across modeling, estimation, and control remains a practical
methodological challenge.

Building on these established components, this paper presents a
systematic methodology for translating distributed mechanistic models
into output-feedback QP-MPC. The methodology coordinates physical-state
selection, learned lifting, estimation, and control through three
contributions:
\begin{enumerate}
 \item A control-oriented physical-state-selection procedure with
 validation-based dimension selection. The selection criteria jointly assess dynamic prediction, measured-output and operational-quantity
 reconstruction, redundancy and reconstructability from input-output
 histories.
 \item An integrated prediction and estimation architecture combining
 a state-inclusive learned lifting, an affine predictor, and a lifted-state estimator informed by empirical model-error analysis. Available measurements initialize predictions, while fixed
 reconstruction maps recover operational quantities for monitoring and control.
 \item A constrained output-feedback MPC design with regulated-output bias correction and a single convex QP per sampling instant, evaluated for closed-loop tracking and computational efficiency.
\end{enumerate}

\begin{figure*}[!htb]
\centering
\includegraphics[width=0.8\textwidth]
{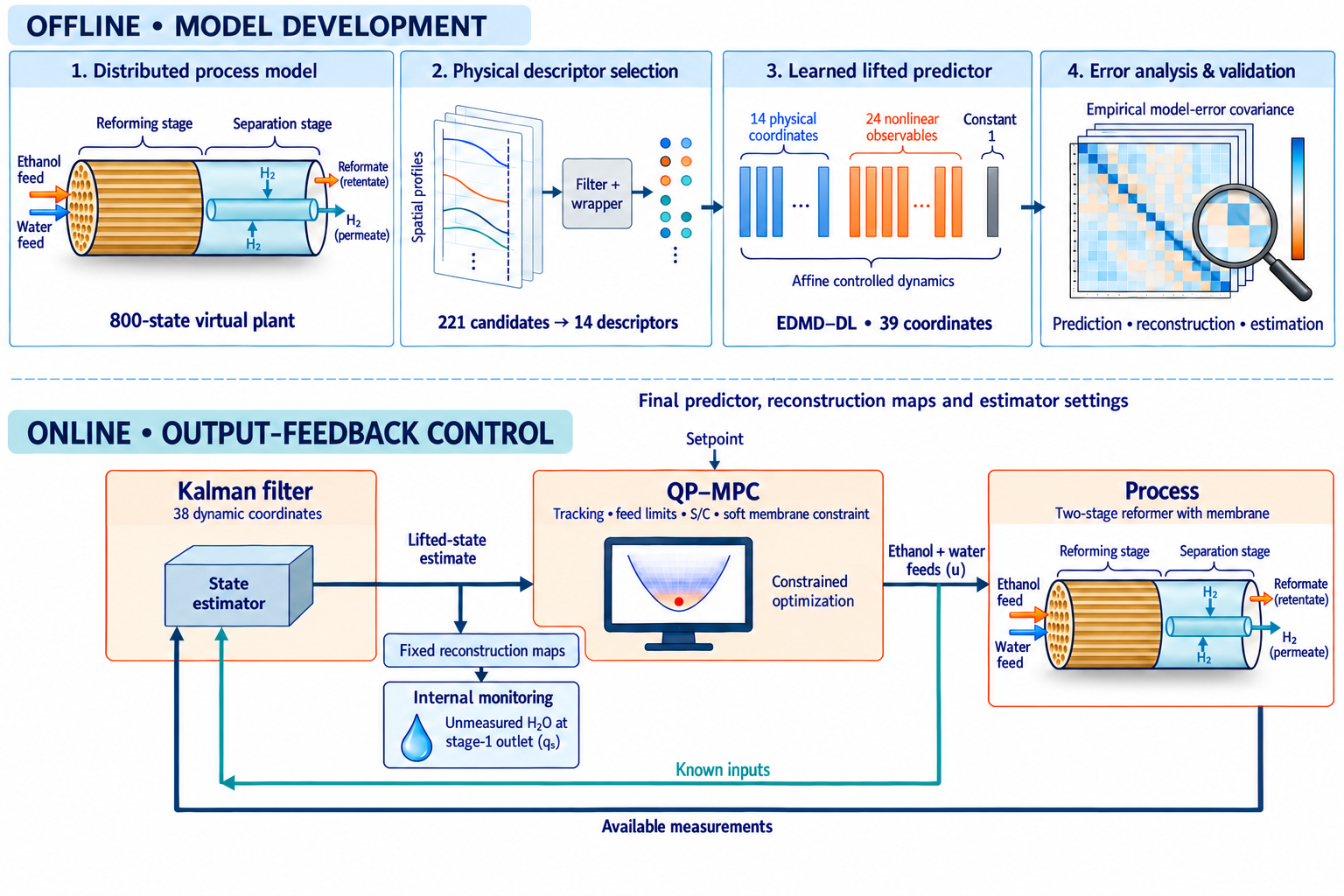}
\vspace{-0.7cm}
\caption{Overview of the proposed methodology. OpenAI image-generation tool assisted with visual drafting. The author(s) reviewed and
refined the illustration.}
\label{fig:methodology_overview}
\end{figure*}

The application considered in this paper is ethanol steam reforming (ESR) with membrane hydrogen
separation, whose coupled reaction, transport and permeation dynamics
provide a demanding test case. Earlier work already developed reduced
linear MPC~\citep{SerraEtAl2017} and fast step-response-based
MPC~\citep{TorchioEtAl2016} for ethanol reformers. The present study uses
the distributed mechanistic benchmark from \citet{ARCILAOSORIO2026124743}
as a virtual plant for data generation and closed-loop assessment. Controller validation is simulation-based; experimental validation
of the underlying process model is reported in the cited benchmark study. Figure~\ref{fig:methodology_overview} summarizes the proposed workflow.

The remainder of this paper is organized as follows. Section~\ref{sec:process_problem} introduces the application
and states the control problem.
Sections~\ref{sec:physical_state_selection}-\ref{sec:koopman_mpc}
develop the feature-selection, prediction, estimation, and control
stages, respectively, together with their validation results.
Section~\ref{sec:conclusions} summarizes the main findings
and outlines future work. 

\section*{Notation}
Bold symbols denote vectors and matrices; individual vector components are written in nonbold notation with coordinate indices. A tilde denotes scaled or normalized quantities, and a hat denotes
an estimate or prediction. The index $k+h|k$ refers to time $k+h$
using information available at time $k$.
The superscript $\mathrm{FOM}$ identifies quantities obtained from the virtual plant. For a finite set $\mathcal D$, $|\mathcal D|$ denotes its cardinality. For vectors, $\|\cdot\|_2$ denotes the Euclidean norm;
for matrices, $\|\cdot\|_F$ denotes the Frobenius norm. The operator $\operatorname{col}(\cdot)$ denotes vertical
stacking of its arguments. $[\mathbf A]_{i,j}$ represents the entry in row $i$ and
column $j$ of a matrix $\mathbf A$.

\section{Process and control problem}
\label{sec:process_problem}
\sloppy
The methodology developed in this work is applied to a hydrogen-production unit integrating two sequential stages: ($i$) catalytic ESR and ($ii$) selective hydrogen separation. In the first stage, prevaporized ethanol and water react over a cobalt-based catalyst through a reaction network comprising ethanol dehydrogenation and decomposition, the water-gas-shift reaction, and acetaldehyde steam reforming. The resulting gas mixture subsequently enters a separation stage equipped with a tubular, dead-end palladium-silver membrane, through which hydrogen selectively permeates according to the available partial-pressure driving force. External heat is supplied along the reactor to sustain the predominantly endothermic process.

\begin{figure}[!htbp]
\centering
\includegraphics[width=\hsize]{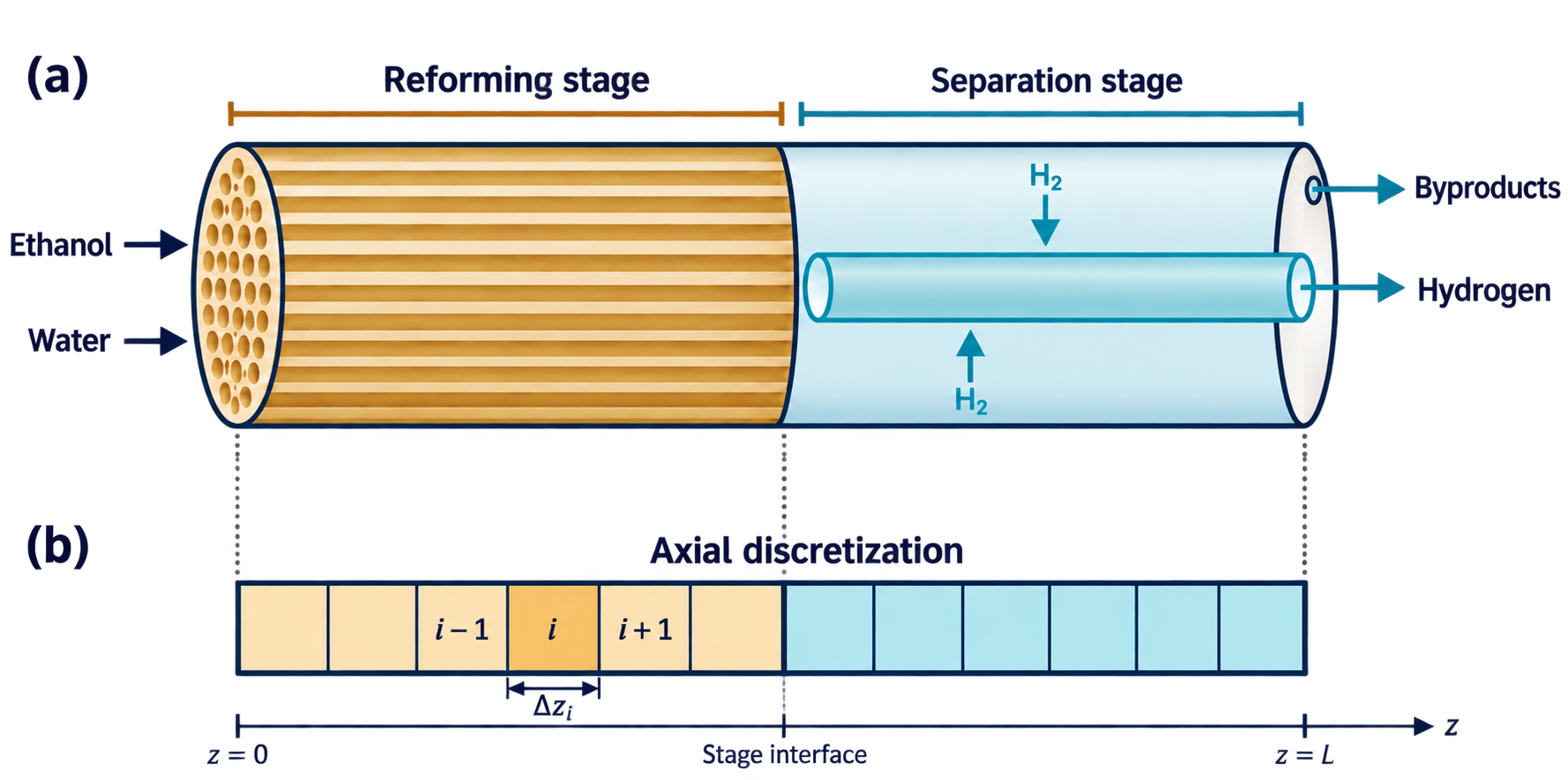}
\caption{(a) Schematic representation of the integrated unit for hydrogen production and separation. (b) Axial discretization of the unit for numerical integration.}
\label{Unit_H2}
\end{figure}

A detailed mechanistic model of the process, including the corresponding PDEs, physical assumptions, chemical reaction kinetics, transport relations, and experimental validation, is reported in~\cite{ARCILAOSORIO2026124743}. The current work does not modify this model; instead, it serves as a high-fidelity virtual plant for data generation and closed-loop evaluation. Under the plug-flow assumption, the model describes the spatial and temporal evolution of seven gas-phase species,
$\{\ce{C2H5OH},\ce{H2O},\ce{CH4},\ce{H2},\ce{CO},\ce{CO2},\ce{CH3CHO}\}$,
together with the gas temperature in both stages. Spatial discretization for numerical integration employs $n_p=50$ nodes per stage and eight dynamical variables per node, yielding a full-order model (FOM) with $n_x=800$ states.  A schematic representation of the unit is shown in Fig.~\ref{Unit_H2}.

Let $\mathbf{x}\in\mathbb{R}^{800}$ denote the FOM state. The manipulated inputs are the inlet molar flow rates of ethanol and water, collected in
\begin{equation}
\mathbf{u}
=
\begin{bmatrix}
F_{\ce{C2H5OH},\mathrm{in}} &
F_{\ce{H2O},\mathrm{in}}
\end{bmatrix}^{\top}
\in\mathbb{R}^{2}.
\end{equation}

The available measurement vector comprises the seven retentate outlet concentrations, the outlet gas temperature, and the permeated-hydrogen molar flow, that is,
\begin{align}
\mathbf{y}
=
\big[&
C_{\ce{C2H5OH},\mathrm{out}}\quad
C_{\ce{H2O},\mathrm{out}}\quad
C_{\ce{CH4},\mathrm{out}}\quad
C_{\ce{H2},\mathrm{out}}\quad
C_{\ce{CO},\mathrm{out}}\notag\\
&C_{\ce{CO2},\mathrm{out}}\quad 
C_{\ce{CH3CHO},\mathrm{out}}\quad
T_{\mathrm{out}}\quad
F_{\ce{H2},\mathrm{perm}}
\big]^{\top}
\in\mathbb{R}^{9}.
\label{eq:measurement_vector}
\end{align}

With a sampling period of $T_s=2$~s, the FOM is represented by the nonlinear discrete-time system\footnote{The sampling period must capture the relevant process dynamics while allowing measurement, estimation, and control computation.}
\begin{subequations}
\label{eq:discrete_fom}
\begin{align}
\mathbf{x}_{k+1}
&=
\mathbf{f}(\mathbf{x}_k,\mathbf{u}_k),\\
\mathbf{y}_k
&=
\mathbf{h}(\mathbf{x}_k),
\end{align}
\end{subequations}
where $\mathbf{f}:\mathcal X\times\mathcal U\rightarrow
\mathbb R^{n_x}$ denotes the nonlinear one-step state-transition
mapping, with $\mathcal X\subseteq\mathbb R^{n_x}$ and
$\mathcal U\subseteq\mathbb R^{n_u}$, $\mathbf{h}:\mathcal X\rightarrow\mathbb R^{n_y}$
denotes the state-to-measurement mapping, and $k\in\mathbb Z_{\geq0}$ is the discrete-time index. During online operation, the distributed state $\mathbf{x}_k$ is unavailable. Direct use of the FOM for predictive control would require an estimate of its high-dimensional state to
initialize predictions at each sampling instant.

Besides predicting measured outputs, a control-oriented reduced
representation should support the recovery of quantities needed
for constraint handling and internal monitoring. For this application,
illustrative operational quantities are collected in the vector
\begin{equation}
\begin{aligned}
\mathbf{q}
=\big[&
C_{\ce{CO},\mathrm{out}}\quad
C_{\ce{H2},\mathrm{out}}\quad
F_{\ce{H2},\mathrm{perm}}
\\
&
g_{\mathrm{mem},\min}\quad
C_{\ce{H2O},\mathrm{out}}^{(1)}\quad
T_{\max}
\big]^{\top}
\in\mathbb{R}^{6},
\end{aligned}
\label{eq:control_relevant_vector}
\end{equation}
where the outlet \ce{CO} and \ce{H2} concentrations help characterize
gas composition, while the permeated-hydrogen flow is the regulated
output. The reforming-stage outlet water concentration,
$C_{\ce{H2O},\mathrm{out}}^{(1)}$, indicates residual steam availability
before membrane separation, while the maximum gas temperature
throughout the unit, $T_{\max}$, monitors peak thermal conditions. Some components of $\mathbf q$ are also measured outputs in
$\mathbf y$, since their availability for estimation does not
eliminate the need to predict them over the control horizon.

For suitable membrane operability, the minimum permeation driving
force is defined according to Sieverts' law as
\begin{equation}
g_{\mathrm{mem},\min}
=
\min_{\zeta\in\mathcal{M}}
\left[
\sqrt{p_{\ce{H2},r}(\zeta)}
-
\sqrt{p_{\ce{H2},p}(\zeta)}
\right],
\label{eq:membrane_driving_force}
\end{equation}
where $\mathcal{M}$ denotes the membrane axial domain and
$p_{\ce{H2},r}$ and $p_{\ce{H2},p}$ are the retentate- and
permeate-side hydrogen partial pressures, respectively.
This quantity has units of $\sqrt{\mathrm{Pa}}$ and quantifies
the weakest local driving force for hydrogen permeation. All six quantities depend on the state, that is,
$\mathbf q_k=\mathbf h_q(\mathbf x_k)$, with
$\mathbf h_q:\mathcal X\rightarrow\mathbb R^6$.

The control objective is to regulate the permeated-hydrogen flow, $y_9=F_{\ce{H2},\mathrm{perm}}$, through coordinated adjustment of the ethanol and water inlet flows, subject to the prescribed bounds
$F_{\ce{C2H5OH},\mathrm{in}}\in[0.0018,0.0024]$~mol/min and
$F_{\ce{H2O},\mathrm{in}}\in[0.0087,0.0108]$~mol/min. Steam availability is additionally constrained through the
steam-to-carbon ratio
\begin{equation}
S/C
=
\frac{F_{\ce{H2O},\mathrm{in}}}
{2F_{\ce{C2H5OH},\mathrm{in}}},
\label{eq:sc_ratio}
\end{equation}
where the factor of two accounts for the two carbon atoms in each ethanol molecule. To maintain sufficient steam availability and mitigate the risk of carbon deposition, a minimum operating ratio of $S/C=2$ is adopted.

\section{Control-oriented selection of the physical reduced-state vector}
\label{sec:physical_state_selection}
The dimension of the FOM motivates a compact control-oriented representation. Reduced-order modeling involves three related choices: the reduced coordinates, their dynamics, and the reconstruction of the original state vector or quantities of interest~\citep{SUN2026100183}. Different reduction methods address these questions in different ways. This section addresses the first by systematically selecting a lower-dimensional, physically interpretable state.

\subsection{Candidate library and control-oriented screening}
\label{subsec:physical_candidate_screening}
The full-order state $\mathbf x_k$ is first transformed into a
library of candidate descriptors
\begin{equation}
\boldsymbol{\chi}_k
=
\boldsymbol{\psi}_{\mathrm{phys}}(\mathbf x_k)
\in\mathbb R^{N_\chi},
\label{eq:physical_candidate_library}
\end{equation}
where each descriptor is a scalar quantity extracted from the
FOM state, and $N_\chi$ is the number of candidates. The fixed map $\boldsymbol{\psi}_{\mathrm{phys}}$  combines local profile values, spatial summaries, and plant-level quantities.

For each stage $s\in\{1,2\}$, the seven species-concentration
profiles and the gas-temperature profile are considered.
At a given time instant, a discretized axial profile is
written as $\mathbf v^{(s)}=[v_1^{(s)},\ldots,v_{n_p}^{(s)}]^\top$. Omitting the stage index for brevity, the following twelve
scalar descriptors are extracted:
\begin{align}
\mathbf d(\mathbf v)=\Bigl[&
v_1,\ v_{i_{25}},\ v_{i_{50}},\ v_{i_{75}},\ v_{n_p}, \bar v,\ s_v,\ \min_i v_i,\ \max_i v_i,\notag \\&
v_{n_p}-v_1,\ \beta_v,\
\max_{1\leq i<n_p}
\frac{|v_{i+1}-v_i|}{\Delta\zeta_s}
\Bigr]^\top .
\end{align}
The indices $i_{25}$, $i_{50}$ and $i_{75}$ identify the nodes
nearest to 25\%, 50\% and 75\% of the interval between the first
and last grid nodes. For the adopted discretization with
$n_p=50$, these indices are 13, 26, and 38, respectively. Likewise, $\overline v$ and $s_v$ denote the mean and sample
standard deviation of the profile values over the spatial grid points, respectively, $\beta_v$ is the least-squares axial slope over the descriptor grid, and
$\Delta\zeta_s$ is its spacing in stage $s$. These descriptors capture local values, overall level,
spatial dispersion, minimum and maximum values, end-to-end variation, overall
axial trend and the steepest local gradient.

Applying the twelve measures to eight profiles in two stages
gives 192 descriptors. An additional 29 plant-level descriptors
comprise eight cross-stage outlet differences, six logarithmic
outlet concentration ratios, three global thermal quantities,
four membrane-driving-force statistics (mean, standard deviation,
minimum and maximum), the permeated-hydrogen flow, and seven stage-length-weighted mean species concentrations. Thus, $N_\chi=192+29=221$. Other physically meaningful descriptors can be considered depending on the specific application.

A filter-wrapper procedure selects the reduced state from this library using FOM-generated trajectories. The dataset contains 300 training, 60 validation, and 60 unseen-test trajectories, each lasting 180~s with 91 samples at sampling time $T_s=2$~s. Entire trajectories are assigned to training, validation or test sets. Training data are used to compute preprocessing statistics and fit auxiliary models; validation data guide screening, subset construction and dimension selection. Test data are reserved
for reporting and post-selection diagnostics. Piecewise-constant inputs span the prescribed inlet-flow ranges with dwell times of 8-24~s. Initial conditions are generated by
propagating the nominal steady state for 9-27~s under bounded
constant input variations, producing dynamically reachable
off-nominal profiles.

\subsection{Filter-stage relevance and redundancy screening}

The filter stage first removes candidates with insufficient variability. For candidate descriptor $j$, let
\begin{equation*}
\mu_{\chi,j}^{\mathrm{tr}}
=
\frac{1}{N_{\mathrm{tr}}}
\sum_{k\in\mathcal D_{\mathrm{tr}}}\chi_{j,k},
\qquad
\sigma_{\chi,j}^{\mathrm{tr}}
=
\sqrt{
\frac{1}{N_{\mathrm{tr}}-1}
\sum_{k\in\mathcal D_{\mathrm{tr}}}
\left(
\chi_{j,k}-\mu_{\chi,j}^{\mathrm{tr}}
\right)^2
}
\end{equation*}
denote its training-set mean and sample standard deviation, respectively. Here, $\chi_{j,k}$ is the descriptor value at sample $k$, $\mathcal D_{\mathrm{tr}}$ is the set of samples belonging to the training trajectories, and $N_{\mathrm{tr}}=|\mathcal D_{\mathrm{tr}}|$ is the total number of training samples.
Candidates are retained if their training values are finite and
\begin{equation*}
\sigma^{\mathrm{tr}}_{\chi,j}>
10^{-8}\max\{1,|\mu^{\mathrm{tr}}_{\chi,j}|\},
\end{equation*}
with descriptor values expressed in their physical units. The factor $10^{-8}$ is a prescribed numerical tolerance. This criterion excludes 29 entries, predominantly concentration descriptors associated with species that remain negligible over part of the considered operating region and fall below the prescribed variability threshold, leaving $N_{\chi,\mathrm{v}}=192$ viable candidates, reindexed
for selection.

The retained descriptors are subsequently standardized as follows:
\begin{equation*}
\widetilde{\chi}_{j,k}
=
\frac{
\chi_{j,k}-\mu_{\chi,j}^{\mathrm{tr}}
}{
\max\left(
\sigma_{\chi,j}^{\mathrm{tr}},
\varepsilon_{\sigma}
\right)
},
\qquad
\varepsilon_{\sigma}=10^{-10},
\label{eq:physical_descriptor_standardization}
\end{equation*}
where $\varepsilon_\sigma$ safeguards the denominator against zero or near-zero values. The inputs are standardized analogously using their training-set means and standard deviations. Thus, each retained descriptor has approximately zero mean and
unit variance on the training data and is evaluated according
to the following criteria:
\begin{enumerate}
\item Input relevance: It measures the statistical dependence
between the future change of descriptor $j$ and the current
manipulated inputs or their increments, that is,
\begin{equation}
r_j^u
=
\frac{1}{n_u}
\sum_{\ell=1}^{n_u}
\max_{h\in\mathcal H}
\left\{
\mathcal I_{\mathrm N}
\left(\Delta_h\chi_{j,k};u_{\ell,k}\right),
\mathcal I_{\mathrm N}
\left(\Delta_h\chi_{j,k};\Delta u_{\ell,k}\right)
\right\},
\label{eq:input_relevance}
\end{equation}
where
$\Delta_h\chi_{j,k}=\chi_{j,k+h}-\chi_{j,k}$,
$\Delta u_{\ell,k}=u_{\ell,k}-u_{\ell,k-1}$,  $n_u=2$ is the number of manipulated inputs, and $\mathcal H=\{1,3,6,12\}$ are the discrete-time indices corresponding to prediction times of 2, 6, 12, and 24~s. Normalized mutual information is defined as
\[
\mathcal I_{\mathrm N}(a;b)
=
\frac{I(a;b)}{\sqrt{H(a)H(b)}},
\]
where $I(a;b)$ denotes mutual information and $H(\cdot)$
denotes entropy. Empirical probabilities are estimated from
training data using up to 12 quantile bins, preserving ties;
constant variables receive a zero score.

\item Future-output relevance: It evaluates whether the current
descriptor contains information about measured outputs at later
times, i.e.,
\begin{equation}
r_j^y
=
\sum_{\ell=1}^{n_y}
\bar w_\ell^y
\max_{h\in\mathcal H}
\mathcal I_{\mathrm N}
\left(
\widetilde{\chi}_{j,k};
\widetilde y_{\ell,k+h}
\right),
\label{eq:output_relevance}
\end{equation}
where $n_y$ is the number of measured outputs and
$\bar w_\ell^y$ sets the relative contribution of each output.
The maximum value retains the strongest association across the
considered horizons.

\item Relevance to control-relevant quantities: It measures how informative the current descriptor is about future control-relevant quantities and is defined as
\begin{equation}
r_j^q
=
\sum_{\ell=1}^{n_q}
\bar w_\ell^q
\max_{h\in\mathcal H}
\mathcal I_{\mathrm N}
\left(
\widetilde{\chi}_{j,k};
\widetilde q_{\ell,k+h}
\right),
\label{eq:operational_relevance}
\end{equation}
where $n_q$ is the number of control-relevant quantities and
$\bar w_\ell^q$ specifies their relative contributions.

\item Measurement-based reconstructability: It addresses whether
a candidate descriptor could be inferred during online operation.
For descriptor $j$, a ridge-regression model is fitted using
the current and five previous samples of measured outputs and
manipulated inputs to estimate its standardized value. It is defined as
\begin{equation}
\widehat{\widetilde{\chi}}_{j,k}
=
\mathbf w_j^\top
\boldsymbol{\phi}_{\mathrm{rec}}
\left(
\widetilde{\mathbf y}_{k-5:k},
\widetilde{\mathbf u}_{k-5:k}
\right),
\label{eq:descriptor_reconstruction}
\end{equation}
where $\boldsymbol{\phi}_{\mathrm{rec}}(\cdot)$ contains a constant term, the historical values, their successive temporal
differences and their elementwise squares, while $\mathbf w_j$
contains the fitted ridge-regression coefficients.
The six time instants span 10~s. Models are fitted on training trajectories and evaluated with validation trajectories. The reconstruction root-mean-square
error (RMSE) of standardized
descriptor $j$ is
\begin{equation}
e_j^{\mathrm{rec}}
=
\sqrt{
\frac{1}{N_{\mathrm{rec}}^{\mathrm{val}}}
\sum_{k\in\mathcal D_{\mathrm{rec}}^{\mathrm{val}}}
\left(
\widetilde{\chi}_{j,k}
-
\widehat{\widetilde{\chi}}_{j,k}
\right)^2
},
\label{eq:descriptor_reconstruction_rmse}
\end{equation}
where $\widehat{\widetilde{\chi}}_{j,k}$ is the regression-based
reconstruction and $\mathcal D_{\mathrm{rec}}^{\mathrm{val}}$
contains the validation samples with a complete input-output
history, with
$N_{\mathrm{rec}}^{\mathrm{val}}
=|\mathcal D_{\mathrm{rec}}^{\mathrm{val}}|$.
The corresponding reconstructability score is
\begin{equation}
r_j^{\mathrm{rec}}
=
\frac{1}{1+e_j^{\mathrm{rec}}},
\label{eq:descriptor_reconstructability}
\end{equation}
so that descriptors accurately inferred from the available
measurements and known input history receive scores close to one.
\end{enumerate}

The weights assigned to measured outputs and control-relevant
quantities are normalized to sum to one,
$\bar w_\ell^y=w_\ell^y/\sum_i w_i^y$ and
$\bar w_\ell^q=w_\ell^q/\sum_i w_i^q$, with
$
\mathbf w^y=
[0.05,0.50,0.25,1,1.20,0.50,0.05,0.75,1.50]^\top
$
and
$
\mathbf w^q=
[1.20,1,1.50,1.20,0.80,0.80]^\top
$
following the component ordering of $\mathbf y$ and $\mathbf q$.

The four relevance criteria generally have different numerical distributions. Therefore, each score is min-max normalized across the viable descriptor set, yielding
$\widetilde r_j^u$,
$\widetilde r_j^y$,
$\widetilde r_j^q$ and
$\widetilde r_j^{\mathrm{rec}}$, which are combined into a weighted
overall descriptor relevance using design weights
\begin{equation}
R_j
=
0.20\,\widetilde r_j^u
+
0.30\,\widetilde r_j^y
+
0.25\,\widetilde r_j^q
+
0.25\,\widetilde r_j^{\mathrm{rec}}.
\label{eq:base_relevance_score}
\end{equation}
The weights sum to one, keeping $R_j$ within $[0,1]$, with a slightly greater emphasis on future-output relevance.

Redundancy is assessed from the absolute Pearson correlation
between descriptor pairs over the training samples, i.e.,
\begin{equation}
\rho_{ij}
=
\left|\operatorname{corr}(\chi_i,\chi_j)\right|,
\label{eq:feature_correlation}
\end{equation}
so that strongly correlated descriptors are treated as potentially
redundant. A minimum redundancy-maximum relevance (mRMR)-type screening procedure favors descriptors
with high control-oriented relevance and limited redundancy. Descriptors are ranked sequentially by penalizing relevance with their mean absolute correlation with already ranked descriptors, using a prescribed redundancy weight of 0.45. The penalty is zero for the first descriptor.
From the $N_{\chi,\mathrm v}=192$ viable descriptors, the first
120 in the resulting ranking are retained for the subsequent
wrapper search. Figure~\ref{fig:physical_state_selection}(a) illustrates
the resulting  relevance-redundancy distribution.

\subsection{Wrapper selection and reduced-state dimension}
\label{subsec:physical_wrapper_selection}

If $\mathcal P \subseteq
\{1,\ldots,N_{\chi,\mathrm v}\}$, $|\mathcal P|=120,$  is the index set of the screened descriptor pool, then the wrapper search evaluates subsets of \(\mathcal P\), i.e., combinations of the screened descriptors rather than individual candidates. For any subset $\mathcal S\subseteq\mathcal P $, a candidate reduced-state vector is
formed by collecting the corresponding components of $\boldsymbol{\chi}_k$, i.e.,
\begin{equation}
\mathbf{x}_{k,\mathcal{S}}^{r}
=
\boldsymbol{\chi}_{k,\mathcal{S}}
\in
\mathbb{R}^{|\mathcal{S}|},
\label{eq:physical_reduced_state_subset}
\end{equation}
where $|\mathcal{S}|$ is the dimension of the candidate reduced state.

Dynamic sufficiency, understood here as the ability of a candidate
reduced state and the applied inputs to predict its future evolution,
is evaluated at prediction horizons $\mathcal H=\{1,3,6,12\}$.
For each horizon $h$, a separate ridge-regression model directly
predicts the future standardized candidate state from its current
value and the intervening input sequence, that is,
\begin{equation}
\widehat{\widetilde{\mathbf x}}_{k+h,\mathcal S}^{r}
=
\mathbf W_{h,\mathcal S}^{\top}
\boldsymbol{\varphi}_{h}
\left(
\widetilde{\mathbf x}_{k,\mathcal S}^{r},
\widetilde{\mathbf u}_{k:k+h-1}
\right),
\qquad h\in\mathcal H.
\label{eq:multihorizon_wrapper_model}
\end{equation}
Here, $\mathbf W_{h,\mathcal S}$ contains the coefficients fitted
on training data, and $\boldsymbol{\varphi}_h$ collects a constant term, the selected coordinates, their elementwise squares, the input
sequence and products of each coordinate with the horizon-averaged
inputs. These models predict each horizon directly, without
recursive propagation.

For each horizon $h$, the standardized reduced-state prediction
RMSE is
\begin{equation}
e_{h,\mathcal S}^{\mathrm{dyn}}
=
\sqrt{
\frac{1}{N_h|\mathcal S|}
\sum_{k\in\mathcal D_h}
\left\|
\widetilde{\mathbf x}_{k+h,\mathcal S}^{r}
-
\widehat{\widetilde{\mathbf x}}_{k+h,\mathcal S}^{r}
\right\|_2^2
},
\label{eq:dynamic_prediction_rmse}
\end{equation}
where $\mathcal D_h$ contains the evaluated starting samples
for which the next $h$ steps are available within the same
trajectory, and $N_h=|\mathcal D_h|$. The hat denotes the direct prediction from~\eqref{eq:multihorizon_wrapper_model}.
The error is averaged over both samples and selected coordinates.
The multi-horizon dynamic error is
\begin{equation}
E_{\mathrm{dyn},\mathcal S}
=
\sqrt{
\frac{
\sum_{h\in\mathcal H}
\omega_h
\left(e_{h,\mathcal S}^{\mathrm{dyn}}\right)^2
}{
\sum_{h\in\mathcal H}\omega_h
}},
\label{eq:dynamic_sufficiency_error}
\end{equation}
with $\boldsymbol{\omega}=[0.15,0.20,0.25,0.40]^\top$,
assigning greater importance to longer prediction horizons.

Auxiliary ridge regressions reconstruct $\mathbf y_k$ and
$\mathbf q_k$ using a constant term, selected coordinates,
current inputs, coordinate squares and coordinate-input
products. Their errors, $E_{y,\mathcal S}$ and $E_{q,\mathcal S}$,
are used to compare candidate subsets; reconstruction accuracy
with the final input-independent lifted maps is evaluated
separately.

Reconstruction errors are scaled by the larger of each variable's
training-set 1st--99th percentile range and a fixed engineering
minimum, preventing excessive weighting of nearly constant quantities. The scaled errors are combined using
weighted RMS aggregation with $\mathbf w^y$ and $\mathbf w^q$.
Reconstructability is assessed through the mean of the selected
descriptors' validation errors from the filter stage
\begin{equation}
E_{\mathrm{rec},\mathcal S}
=
\frac{1}{|\mathcal S|}
\sum_{j\in\mathcal S}e_j^{\mathrm{rec}}.
\end{equation}

Candidate subsets are then compared using a weighted composite
wrapper criterion, with greater emphasis on dynamic sufficiency as follows:
\begin{equation}
J(\mathcal S)
=
0.35E_{\mathrm{dyn},\mathcal S}
+
0.25E_{y,\mathcal S}
+
0.25E_{q,\mathcal S}
+
0.15E_{\mathrm{rec},\mathcal S}.
\label{eq:physical_selection_composite}
\end{equation}
These fixed design weights balance dynamic prediction,
measured-output reconstruction, operational-quantity reconstruction
and reconstructability. All errors are dimensionless: $E_{\mathrm{dyn}}$ and
$E_{\mathrm{rec}}$ use standardized descriptors, while
$E_y$ and $E_q$ use engineering scales.

A greedy forward wrapper search builds nested subsets by adding
one descriptor at a time. Candidate additions are evaluated using
$J_{\mathrm{proxy}}$, which retains the terms, weights and
prediction horizons of~\eqref{eq:physical_selection_composite}
while reducing the training samples used for fitting. Implementation details are provided in~\ref{app:wrapper_proxy}. The next descriptor is selected as
\begin{equation}
j^\star
=
\arg\min_{j\in\mathcal P\setminus\mathcal S}
\left[
J_{\mathrm{proxy}}(\mathcal S\cup\{j\})
+
\lambda_\rho\rho_{\max}(j,\mathcal S)^2
\right],
\qquad \lambda_\rho=0.01,
\label{eq:greedy_physical_selection}
\end{equation}
where the prescribed weight $\lambda_\rho$ limits the added
redundancy penalty to 0.01, $j^\star$ is the selected index, and
\begin{equation}
\rho_{\max}(j,\mathcal S)
=
\max_{i\in\mathcal S}
\left|\operatorname{corr}(\chi_j,\chi_i)\right|
\end{equation}
is the maximum absolute correlation with the selected descriptors,
defined as zero for an empty subset.

\begin{figure*}[!htb]
\centering
\includegraphics[width=1.0\textwidth]
{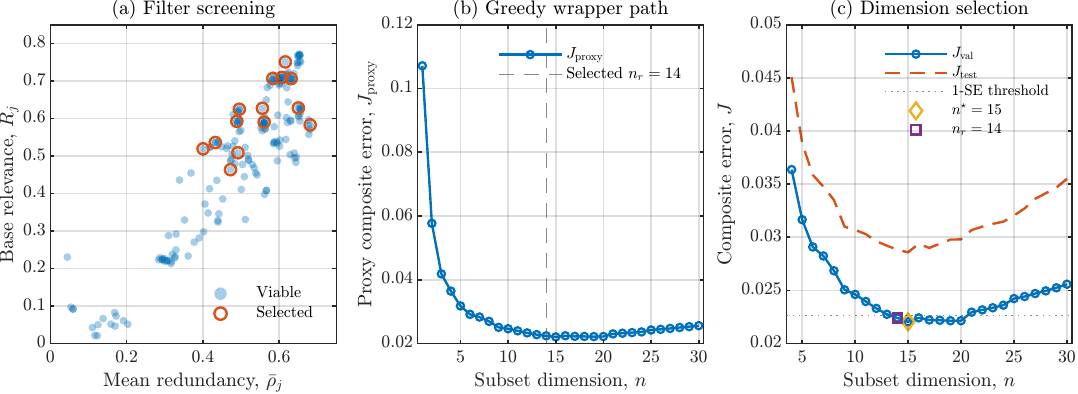}
\caption{Control-oriented physical-state selection.
(a) Filter-stage relationship between the base relevance $R_j$ and mean redundancy $\bar{\rho}_j$ of viable and selected descriptors.
(b) Evolution of the proxy composite criterion during greedy forward wrapper selection.
(c) Validation-based dimension selection using the one-standard-error
threshold; the unseen-test curve is a post-selection diagnostic.}
\label{fig:physical_state_selection}
\end{figure*}

Candidates satisfying
\begin{equation}
\rho_{\max}(j,\mathcal S)\geq0.995
\end{equation}
are excluded from the minimization
in~\eqref{eq:greedy_physical_selection}. This prescribed threshold excludes nearly perfectly correlated
descriptors, while the soft penalty favors less redundant additions.
The resulting greedy path is shown in
Fig.~\ref{fig:physical_state_selection}(b).
Nested subsets with dimensions $4\leq n\leq30$ are then
evaluated using the full criterion on validation trajectories.

Finally, rather than selecting the absolute minimum,
the reduced-state dimension is chosen using the
one-standard-error rule
\begin{equation}
n_r
=
\min
\left\{
n:
J_{\mathrm{val}}(n)
\leq
J_{\mathrm{val}}(n^\star)
+
\operatorname{SE}
\left[J_{\mathrm{val}}(n^\star)\right]
\right\},
\label{eq:one_se_rule}
\end{equation}
where $n^\star=\arg\min_n J_{\mathrm{val}}(n)$.
The smallest dimension within a trajectory-based standard-error
margin of the minimum is retained. This margin provides a
heuristic allowance for validation variability; its calculation
is detailed in~\ref{app:dimension_selection}.

Figure~\ref{fig:physical_state_selection}(c) shows the
dimension-selection results. The minimum validation criterion
occurs at $n^\star=15$, with $J_{\mathrm{val}}(15)=0.022039$,
while the corresponding one-standard-error threshold is
$0.022659$. The smallest model satisfying this threshold
has $n_r=14$, with $J_{\mathrm{val}}(14)=0.022398$.
The value of the unseen-test criterion for this representation is
$J_{\mathrm{test}}=0.028815$ and does not enter the selection
decision.

\subsection{Selected physical coordinates and generalization}
\label{subsec:selected_physical_state}

The selected physical reduced state is
\begin{equation}
\mathbf x_k^r
=
[x_{1,k}^r,\ldots,x_{14,k}^r]^\top
\in\mathbb R^{14}.
\label{eq:selected_physical_state}
\end{equation}
Table~\ref{tab:selected_physical_state} lists its coordinates,
with local descriptors identified by stage and node index
according to Section~\ref{subsec:physical_candidate_screening}.
The water descriptors retain spatial information on steam
availability, while the thermal descriptors describe temperature
level, extrema, dispersion and axial variation.

\begin{table*}[!t]
\centering
\caption{Coordinates of the selected 14-dimensional physical reduced state.}
\label{tab:selected_physical_state}
\small
\begin{tabularx}{\textwidth}{
c
c
>{\centering\arraybackslash}p{2.0cm}
>{\raggedright\arraybackslash}X
}
\toprule
Coordinate &
Stage &
Variable &
Physical descriptor \\
\midrule

$x_1^r$ &
Global &
\ce{H2} &
$\langle C_{\ce{H2}}\rangle_L$: length-weighted mean hydrogen concentration over the complete hydrogen production unit \\

$x_2^r$ &
1 &
\ce{H2O} &
$\overline{C}_{\ce{H2O}}^{(1)}$: spatial mean water concentration in the reforming stage \\

$x_3^r$ &
2 &
\ce{H2O} &
$C_{\ce{H2O},\mathrm{out}}^{(2)}$: outlet water concentration of the separation stage \\

$x_4^r$ &
1 &
$T$ &
$\displaystyle
\max_{1\leq i<n_p}
\frac{|T_{i+1}^{(1)}-T_i^{(1)}|}{\Delta\zeta_1}$: maximum absolute axial temperature gradient \\

$x_5^r$ &
1 &
\ce{CO2} &
$C_{\ce{CO2},1}^{(1)}$: carbon-dioxide concentration at the first spatial node \\

$x_6^r$ &
1 &
\ce{H2O} &
$C^{(1)}_{\mathrm{H_2O},13}$: water concentration at node 13
of the reforming stage \\

$x_7^r$ &
1 &
$T$ &
$T_{\min}^{(1)}$: minimum reforming-stage temperature \\

$x_8^r$ &
2 &
\ce{H2O} &
$\overline{C}_{\ce{H2O}}^{(2)}$: spatial mean water concentration in the separation stage \\

$x_9^r$ &
1 &
\ce{H2O} &
$C^{(1)}_{\mathrm{H_2O},26}$: water concentration at node 26
of the reforming stage \\

$x_{10}^r$ &
1 &
\ce{H2O} &
$C_{\ce{H2O},1}^{(1)}$: water concentration at the first spatial node \\

$x_{11}^r$ &
1 &
$T$ &
$\overline{T}^{(1)}$: spatial mean reforming-stage temperature \\

$x_{12}^r$ &
1 &
$T$ &
\(s_T^{(1)}\): spatial standard deviation of the reforming-stage temperature \\

$x_{13}^r$ &
2 &
\ce{H2O} &
$C^{(2)}_{\mathrm{H_2O},13}$: water concentration at node 13
of the separation stage \\

$x_{14}^r$ &
2 &
\ce{H2O} &
$C^{(2)}_{\mathrm{H_2O},38}$: water concentration at node 38
of the separation stage \\

\bottomrule
\end{tabularx}
\end{table*}

\begin{figure*}[!htb]
\centering
\includegraphics[width=\textwidth]
{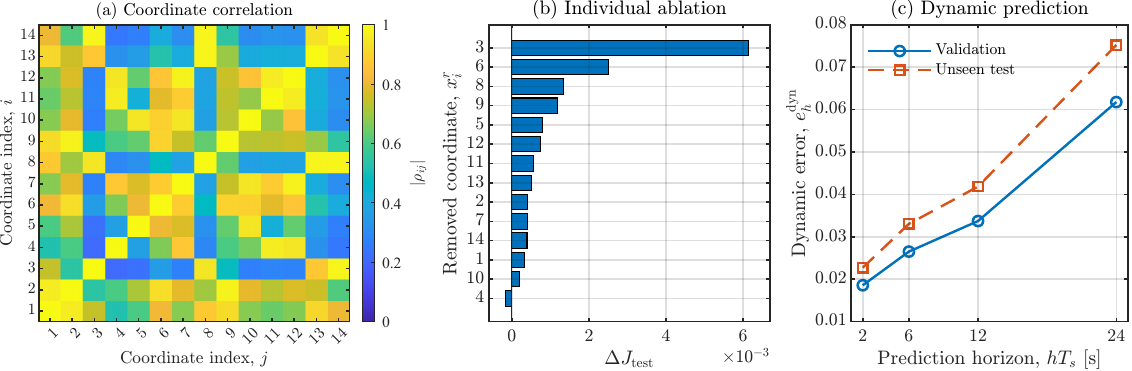}
\caption{Diagnostics of the selected physical reduced state.
(a) Absolute pairwise correlations.
(b) Post-selection individual ablation measured by the change in unseen-test composite error, $\Delta J_{\mathrm{test}}$, after removing each selected coordinate. The unseen-test ablation is used only as a diagnostic and does not modify the validation-based selection.
(c) Validation and unseen-test dynamic prediction errors.}
\label{fig:physical_state_diagnostics}
\end{figure*}

Figure~\ref{fig:physical_state_diagnostics}(a) shows the absolute
pairwise correlations of the selected coordinates.
The largest off-diagonal value is 0.9836, below the exclusion
threshold of 0.995. Several water descriptors remain strongly
correlated, motivating an assessment of their contribution
within the selected representation.

The individual ablations in
Fig.~\ref{fig:physical_state_diagnostics}(b) show that removing
the stage-2 outlet water concentration increases the unseen-test
composite criterion by 21.4\%, while removing the stage-1 water
concentration at node 13 increases it by 8.7\%.
Removing all stage-1 or all stage-2 coordinates increases the
criterion from 0.02882 to 0.05610 or 0.04974, respectively.
These results support retaining information from both stages.
Removing the maximum temperature-gradient descriptor produces
a small decrease of 0.6\%. The auxiliary prediction and reconstruction models are refitted
after each removal. Dynamic and reconstructability errors concern
the remaining coordinates, whereas output and operational-quantity
reconstruction retain the same targets.

Figure~\ref{fig:physical_state_diagnostics}(c) shows increasing
prediction error with horizon and similar trends on validation
and unseen-test trajectories. The unseen-test dynamic RMSE
increases from 0.02272 at 2~s to 0.07521 at 24~s.
These results assess the predictive information retained by
the physical coordinates through direct auxiliary models.

Table~\ref{tab:physical_state_performance} summarizes the
aggregate results. The composite criterion increases from
0.02240 on validation data to 0.02882 on unseen-test data,
with the latter providing an assessment on trajectories
excluded from selection.

\begin{table}[H]
\centering
\caption{Validation and unseen-test performance of the selected physical reduced state ($n_r=14$).}
\label{tab:physical_state_performance}
\small
\resizebox{\columnwidth}{!}{%
\begin{tabular}{lcc}
\toprule
Criterion & Validation & Unseen test \\
\midrule
Dynamic sufficiency, $E_{\mathrm{dyn}}$
& 0.0447 & 0.0547 \\

Output reconstruction, $E_y$
& 0.0012 & 0.0024 \\

Control-relevant reconstruction, $E_q$
& 0.0089 & 0.0135 \\

Measurement-based reconstructability, $E_{\mathrm{rec}}$
& 0.0280 & 0.0379 \\

\midrule
Composite criterion, $J$
& 0.0224 & 0.0288 \\
\bottomrule
\end{tabular}%
}
\end{table}

\section{Koopman-based predictor}
\label{sec:edmddl}

The selected reduced state provides the coordinates to obtain a compact recursive model capable of propagating $\mathbf{x}_{k}^{r}$ under the manipulated inputs for prediction and
control. This section develops a Koopman-based predictor with learned
observables and an affine controlled structure that enables convex
QP-MPC~\citep{KordaMezic2018}, while leaving unrepresented state-input interactions as part of the approximation error~\citep{IacobTothSchoukens2024}. For further details on the
Koopman operator framework and its extension to controlled systems,
the reader is referred to these references.

\subsection{Lifting and affine controlled predictor}
\label{subsec:edmddl_formulation}

Before lifting and identification, the physical reduced state, manipulated
inputs, and measured outputs are expressed in scaled coordinates, that is,
\begin{equation*}
\widetilde{\mathbf{x}}_k^r
=
\mathbf{S}_x^{-1}
\left(\mathbf{x}_k^r-\boldsymbol{\mu}_x\right),
\quad
\widetilde{\mathbf{u}}_k
=
\mathbf{S}_u^{-1}
\left(\mathbf{u}_k-\boldsymbol{\mu}_u\right),
\quad
\widetilde{\mathbf{y}}_k
=
\mathbf{S}_y^{-1}
\left(\mathbf{y}_k-\boldsymbol{\mu}_y\right).
\end{equation*}

The centering vectors contain the corresponding training-set
means. The diagonal matrices $\mathbf{S}_x$ and $\mathbf{S}_u$
contain training-set standard deviations, whereas $\mathbf{S}_y$
contains prescribed output engineering scales.

A state-inclusive nonlinear lifting is defined as
\begin{equation}
\mathbf{z}_k
=
\boldsymbol{\psi}_{\theta}
\left(\widetilde{\mathbf{x}}_k^r\right)
=
\begin{bmatrix}
1\\
\widetilde{\mathbf{x}}_k^r\\
\boldsymbol{\eta}_{\theta}
\left(\widetilde{\mathbf{x}}_k^r\right)
\end{bmatrix}
\in\mathbb{R}^{n_z},
\qquad
n_z=1+n_r+n_{\eta},
\label{eq:edmddl_lifting}
\end{equation}
where
$\boldsymbol{\eta}_{\theta}:\mathbb{R}^{n_r}\rightarrow
\mathbb{R}^{n_{\eta}}$
is a feedforward neural network with trainable parameters
$\theta$. The components of $\boldsymbol{\psi}_{\theta}$
are the observables: a constant, the standardized physical
coordinates, and $n_{\eta}$ learned nonlinear functions.

Separating the constant coordinate gives
\begin{equation}
\bar{\mathbf{z}}_k
=
\begin{bmatrix}
\widetilde{\mathbf{x}}_k^r\\
\boldsymbol{\eta}_{\theta}
\left(\widetilde{\mathbf{x}}_k^r\right)
\end{bmatrix}
\in\mathbb{R}^{n_z-1}.
\label{eq:dynamic_lifted_state}
\end{equation}
The physical coordinates are retained explicitly and recovered
without a learned decoder, that is,
\begin{equation*}
\widetilde{\mathbf{x}}_k^r
=
\mathbf{C}_x\bar{\mathbf{z}}_k,
\qquad
\mathbf{x}_k^r
=
\boldsymbol{\mu}_x+
\mathbf{S}_x\mathbf{C}_x\bar{\mathbf{z}}_k,
\qquad
\mathbf{C}_x=
\begin{bmatrix}
\mathbf{I}_{n_r} &
\mathbf{0}_{n_r\times n_{\eta}}
\end{bmatrix},
\end{equation*}
where $\mathbf{I}_{n_r}$ is the identity matrix and
$\mathbf{0}_{n_r\times n_\eta}$ is the zero matrix
of the indicated dimensions. Thus, the learned observables enrich the dynamical representation
while preserving direct access to the selected physical coordinates.

Their evolution is approximated by an affine controlled predictor
\begin{equation}
\bar{\mathbf{z}}_{k+1}
\approx
\mathbf{a}
+
\mathbf{A}\bar{\mathbf{z}}_k
+
\mathbf{B}\widetilde{\mathbf{u}}_k.
\label{eq:dynamic_lifted_predictor}
\end{equation}
Including the constant coordinate yields the equivalent form
\begin{equation}
\mathbf{z}_{k+1}
\approx
\mathbf{A}_z\mathbf{z}_k
+
\mathbf{B}_z\widetilde{\mathbf{u}}_k,
\label{eq:full_lifted_predictor}
\end{equation}
with
\begin{equation}
\mathbf{A}_z
=
\begin{bmatrix}
1 & \mathbf{0}\\
\mathbf{a} & \mathbf{A}
\end{bmatrix},
\qquad
\mathbf{B}_z
=
\begin{bmatrix}
\mathbf{0}\\
\mathbf{B}
\end{bmatrix}.
\label{eq:full_lifted_matrices}
\end{equation}
The constant coordinate represents affine offsets and is preserved
exactly by the predictor. Its associated unit eigenvalue is
structural; spectral properties of the dynamic subsystem are
therefore evaluated using $\mathbf{A}$.

Measured outputs are reconstructed through an affine map
without a direct input term
\begin{equation}
\widehat{\widetilde{\mathbf{y}}}_k
=
\mathbf{c}_y+\bar{\mathbf{C}}_y\bar{\mathbf{z}}_k.
\label{eq:edmddl_output}
\end{equation}
Physical outputs are recovered as
$\widehat{\mathbf{y}}_k
=\boldsymbol{\mu}_y+
\mathbf{S}_y\widehat{\widetilde{\mathbf{y}}}_k$.
For lifted physical-state samples, the reconstruction residual is
$\mathbf{e}_{y,k}
=\widetilde{\mathbf{y}}_k-
\widehat{\widetilde{\mathbf{y}}}_k$.
Equivalently, the constant coordinate incorporates the offset
$\widehat{\widetilde{\mathbf{y}}}_k
=
[\mathbf{c}_y\;\bar{\mathbf{C}}_y]\mathbf{z}_k$.

\subsection{Training data and output normalization}
\label{subsec:edmddl_data}

The training set provides 27,000 one-step transitions for model
fitting, while the validation set guides architecture selection. The final predictor is
fixed before unseen-test evaluation.

For the output scaling introduced above,
$\mathbf{S}_y=\operatorname{Diag}(s_{y,1},\ldots,s_{y,n_y})$,
with
\begin{equation}
s_{y,i}
=
\max\left\{
P_{99}(y_i)-P_{1}(y_i),\;
s_{y,i}^{\min}
\right\},
\label{eq:engineering_output_scaling}
\end{equation}
where $P_1$ and $P_{99}$ are the training-set percentiles,
and $s_{y,i}^{\min}$ is a prescribed engineering scale floor
in the physical units of output $i$. The percentile range represents the typical variation of each
output, while the engineering floor prevents division by a
very small scale when that output varies slightly. This fact avoids amplifying small absolute errors solely because of low output
variability. The same scales are used for model training and
performance assessment. The prescribed scale floors and final engineering scales are reported in~\ref{app:implementation_details}.

\subsection{EDMD-DL training}
\label{subsec:edmddl_training}

The learned dictionary~\citep{LiEtAl2017} is combined with
an affine controlled predictor~\citep{KordaMezic2018}.
The neural lifting, predictor parameters and output
reconstruction map are optimized jointly through one-step
consistency and recursive multistep prediction.

For each FOM transition, the dynamic lifted-state defect is
\begin{equation}
\boldsymbol{\varepsilon}^{\mathrm{cl}}_k
=
\bar{\mathbf{z}}_{k+1}
-
\left(
\mathbf{a}
+\mathbf{A}\bar{\mathbf{z}}_k
+\mathbf{B}\widetilde{\mathbf{u}}_k
\right),
\label{eq:closure_residual}
\end{equation}
where both lifted states, at $k$ and at $k+1$, are evaluated from the corresponding
physical reduced states using~\eqref{eq:dynamic_lifted_state}. An aggregate relative closure diagnostic is
\begin{equation}
E_{\mathrm{cl}}
=
\frac{
\left\|
\mathbf{Z}^{+}
-\mathbf{a}\mathbf{1}^{\top}
-\mathbf{A}\mathbf{Z}^{-}
-\mathbf{B}\mathbf{U}
\right\|_F
}{
\left\|\mathbf{Z}^{+}\right\|_F
},
\label{eq:closure_metric}
\end{equation}
where the columns of $\mathbf{Z}^{-}$ and $\mathbf{Z}^{+}$
contain the dynamic lifted coordinates before and after each
evaluated transition, $\mathbf{U}$ contains the corresponding
scaled inputs, and $\mathbf{1}$ is a vector of unitary entries with suitable dimensions. This diagnostic measures the empirical one-step mismatch
of the affine lifted dynamics.

Starting from $\bar{\mathbf{z}}_k$, recursive prediction gives
\begin{equation}
\widehat{\bar{\mathbf{z}}}_{k+h|k}
=
\mathbf{A}^{h}\bar{\mathbf{z}}_k
+
\sum_{j=0}^{h-1}
\mathbf{A}^{h-1-j}
\left(
\mathbf{a}
+\mathbf{B}\widetilde{\mathbf{u}}_{k+j}
\right).
\label{eq:multistep_lifted_prediction}
\end{equation}
The scaled physical-state prediction is obtained through
$\mathbf{C}_x$, and the output prediction through
the affine map in~\eqref{eq:edmddl_output}.

The training objective combines lifted closure, physical-state
prediction, output prediction and parameter regularization as follows:
\begin{equation}
\mathcal{L}
=
\lambda_{\mathrm{cl}}\mathcal{L}_{\mathrm{cl}}
+\lambda_x\mathcal{L}_x
+\lambda_y\mathcal{L}_y
+\lambda_{\mathrm{reg}}\mathcal{L}_{\mathrm{reg}}.
\label{eq:edmddl_loss}
\end{equation}
For a batch of $M$ windows with a training horizon of $H$
prediction steps, let $m=1,\ldots,M$ index the window and
$h=1,\ldots,H$ the prediction step. The reference lifted states $\bar{\mathbf{z}}_{m,h}$
are computed from the physical reduced-state samples.
Predictions are initialized with
$\widehat{\bar{\mathbf{z}}}_{m,0}
=\bar{\mathbf{z}}_{m,0}$ and propagated as
\begin{equation}
\widehat{\bar{\mathbf{z}}}_{m,h}
=
\mathbf{a}
+\mathbf{A}\widehat{\bar{\mathbf{z}}}_{m,h-1}
+\mathbf{B}\widetilde{\mathbf{u}}_{m,h-1}.
\end{equation}
The data-fitting terms are
\begin{align}
\mathcal{L}_{\mathrm{cl}}
&=
\frac{1}{MH(n_z-1)}
\sum_{m=1}^{M}\sum_{h=1}^{H}
\left\|
\bar{\mathbf{z}}_{m,h}
-\mathbf{a}
-\mathbf{A}\bar{\mathbf{z}}_{m,h-1}
-\mathbf{B}\widetilde{\mathbf{u}}_{m,h-1}
\right\|_2^2,
\\
\mathcal{L}_x
&=
\frac{1}{MHn_r}
\sum_{m=1}^{M}\sum_{h=1}^{H}
\left\|
\mathbf{C}_x\widehat{\bar{\mathbf{z}}}_{m,h}
-\widetilde{\mathbf{x}}^r_{m,h}
\right\|_2^2,
\\
\mathcal{L}_y
&=
\frac{1}{MHn_y}
\sum_{m=1}^{M}\sum_{h=1}^{H}
\left\|
\mathbf{c}_y
+\bar{\mathbf{C}}_y\widehat{\bar{\mathbf{z}}}_{m,h}
-\widetilde{\mathbf{y}}_{m,h}
\right\|_2^2.
\end{align}
The closure term uses reference lifted states at each
transition, whereas the state and output terms use recursive
predictions. Their combination promotes one-step consistency
and predictive accuracy over the training horizon.
Each term is averaged over windows, prediction steps and
the corresponding coordinates; the constant observable
is excluded from the closure loss.

The regularization term is
\begin{equation}
\mathcal{L}_{\mathrm{reg}}
=
\|\mathbf{A}\|_F^2
+\|\mathbf{B}\|_F^2
+\|\bar{\mathbf{C}}_y\|_F^2
+\sum_{\ell_{\mathrm{NN}}=1}^{L_{\mathrm{NN}}}
\|\mathbf W_{\ell_{\mathrm{NN}}}\|_F^2,
\end{equation}
where $\mathbf W_{\ell_{\mathrm{NN}}}$ is the weight matrix
of neural-network layer $\ell_{\mathrm{NN}}$, and
$L_{\mathrm{NN}}$ is the number of layers with trainable weights. Affine offsets and network biases are not penalized. The loss-function weights are
\begin{equation*}
\lambda_{\mathrm{cl}}=\lambda_x=\lambda_y=1,
\qquad
\lambda_{\mathrm{reg}}=10^{-7}.
\end{equation*}

Unit weights assign equal nominal importance to the three
scaled, averaged fitting losses, while $10^{-7}$ introduces
a small parameter penalty. These values are prescribed design choices. The final training horizon is $H=12$ (24~s), with all
prediction steps contributing to the objective.
Performance is reported at 2, 6, 12 and 24~s.
Extending the training horizon to 48~s did not improve
the 24-s validation performance.
The relative diagnostic $E_{\mathrm{cl}}$ is reported separately
from the mean-squared closure loss $\mathcal{L}_{\mathrm{cl}}$.

\subsection{Lifted-dimension and architecture selection}
\label{subsec:edmddl_architecture}

The number of learned observables is selected from
$n_{\eta}\in\{8,16,24,32,48\}$, corresponding to
$n_z\in\{23,31,39,47,63\}$.
All candidates use two hidden layers of 64 neurons with
hyperbolic-tangent ($\tanh$) activation functions and a linear output layer of size $n_{\eta}$.
For this comparison, windows start at $k=0,3,\ldots,78$
within each training trajectory, with indexing restarted
for every trajectory. Each window contains 12 prediction steps
and remains entirely within its trajectory, yielding
27 windows per trajectory and 8,100 across the 300
training trajectories.

Selection uses a relative validation criterion combining
physical reduced-state and measured-output prediction errors as follows:
\begin{equation}
J_{\mathrm{rel}}
=
\frac{1}{2|\mathcal H|}
\sum_{h\in\mathcal H}
\left[
\frac{E_x^{\mathrm{EDMD-DL}}(h)}
     {E_x^{\mathrm{glob}}(h)}
+
\frac{E_y^{\mathrm{EDMD-DL}}(h)}
     {E_y^{\mathrm{glob}}(h)}
\right],
\label{eq:Jrel}
\end{equation}
where $\mathcal{H}=\{1,3,6,12\}$,
corresponding to prediction horizons of 2, 6, 12 and 24~s.
The superscript $\mathrm{glob}$ denotes a global affine
baseline, which provides a common normalization reference. For either predictor, the validation errors are
\begin{align}
E_x(h)
&=
\sqrt{
\frac{1}{n_rN_h}
\sum_{j=1}^{N_h}
\left\|
\widetilde{\mathbf{x}}_{j,h}^r
-
\widehat{\widetilde{\mathbf{x}}}_{j,h}^r
\right\|_2^2
},
\label{eq:errorx}\\
E_y(h)
&=
\sqrt{
\frac{1}{n_yN_h}
\sum_{j=1}^{N_h}
\left\|
\widetilde{\mathbf{y}}_{j,h}
-
\widehat{\widetilde{\mathbf{y}}}_{j,h}
\right\|_2^2
},
\label{eq:errory}
\end{align}
where $j$ indexes the $N_h$ prediction instances at the
$h$-step horizon across the validation trajectories. All admissible prediction starting points are evaluated,
giving $N_h=60(91-h)$ for the validation set.

\begin{figure*}[t]
\centering
\includegraphics[width=0.9\textwidth]
{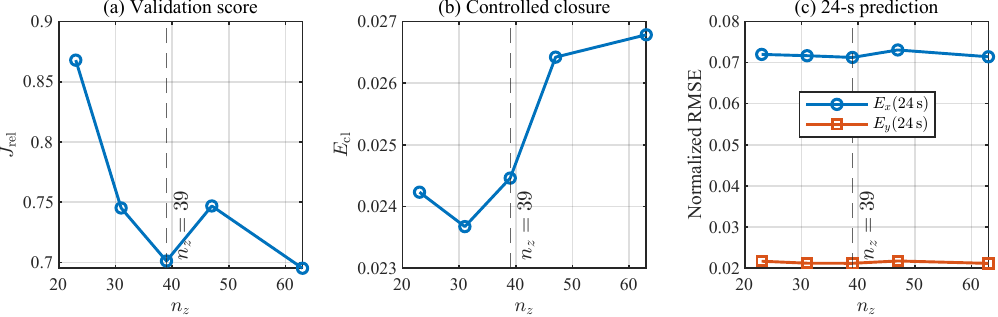}
\caption{Learned lifting dimension selection:
(a) relative validation criterion;
(b) relative closure diagnostic;
(c) physical-state and output prediction errors at 24~s.}
\label{fig:latent_dimension_selection}
\end{figure*}

Figure~\ref{fig:latent_dimension_selection}(a) shows that
the smallest lifting gives the largest relative validation
error, while improvements beyond $n_{\eta}=24$ are small.
Increasing $n_z$ from 39 to 63 reduces $J_{\mathrm{rel}}$
by less than 1\% while adding approximately 62\% more
lifted coordinates. The following compact configuration at the
beginning of this plateau is therefore retained:
\begin{equation*}
n_{\eta}=24,
\qquad n_z=39.
\label{eq:selected_nz}
\end{equation*}
Figure~\ref{fig:latent_dimension_selection}(b) and~(c) provide the corresponding closure
diagnostic and 24-s prediction errors. Three training runs with random seeds 1, 2 and 3
(MATLAB\textsuperscript{\textregistered} Twister generator) give the following validation
results, reported as mean $\pm$ sample standard deviation:
$E_{\mathrm{cl}}=0.0247\pm0.0003$,
$E_x(12)=0.0710\pm0.0003$ and
$E_y(12)=0.0212\pm0.0001$,
indicating low variability across the evaluated runs.

The predictor with the lowest 24-s reduced-state validation
RMSE among the three runs is then refined using all
23,700 admissible 12-step training windows, with a reduced
learning rate of $10^{-4}$ and validation-based early stopping. This stopping  monitors the total validation loss, including
regularization, and restores the checkpoint selected using
the prescribed minimum improvement and patience. Refinement resets the Adam moments and retains the initial
predictor if no qualifying improvement occurs. Table~\ref{tab:edmddl_configuration} summarizes the final
configuration. 

\begin{table}[!htb]
\centering
\caption{Final configuration of the EDMD-DL predictor.}
\label{tab:edmddl_configuration}
\small
\resizebox{\columnwidth}{!}{%
\begin{tabular}{lc}
\toprule
Setting & Selected value \\
\midrule
Physical reduced-state dimension, $n_r$ & 14 \\
Learned nonlinear coordinates, $n_{\eta}$ & 24 \\
Total lifted dimension, $n_z$ & 39 \\
Encoder architecture & $14$--$64$--$64$--$24$ \\
Hidden-layer activation & $\tanh$ \\
Encoder output layer & Linear \\
Initial learning rate & $10^{-3}$ \\
Final-refinement learning rate & $10^{-4}$ \\
Optimizer & Adam \\
Adam parameters $(\beta_1,\beta_2,\varepsilon)$
& $(0.9,0.999,10^{-8})$ \\
Maximum epochs: initial / refinement & 450 / 120 \\
Validation interval [epochs]: initial / refinement & 20 / 5 \\
Early-stopping patience [checks]: initial / refinement & 10 / 8 \\
Minimum absolute validation-loss improvement & $10^{-6}$ \\
Mini-batch size & 256 \\
Recursive training horizon & 12 steps (24 s) \\
$\lambda_{\mathrm{cl}},\lambda_x,\lambda_y$ & $1,1,1$ \\
$\lambda_{\mathrm{reg}}$ & $10^{-7}$ \\
Training trajectories & 300 \\
Validation trajectories & 60 \\
Unseen-test trajectories & 60 \\
Sampling time, $T_s$ & 2 s \\
\bottomrule
\end{tabular}%
}
\end{table}

For the final refined predictor, the dynamic lifted matrix
has dimension 38 and spectral radius $\rho(\mathbf{A})=0.8849$, so the predictor converges to a unique equilibrium under constant inputs,
with a vanishing influence of its initial condition. Table~\ref{tab:multistep_closure} reports relative lifted-state
prediction errors over increasing horizons. These errors are computed
as in~\eqref{eq:closure_metric}, replacing the one-step
predictions by recursive $h$-step predictions and using the
corresponding reference lifted states. Validation and unseen-test
errors remain similar across the evaluated horizons, supporting
generalization of the lifted predictions to held-out trajectories.

\begin{table}[!htb]
\centering
\caption{Relative multistep lifted-state prediction errors
of the final predictor, excluding the constant coordinate.}
\label{tab:multistep_closure}
\small
\begin{tabular}{lcccc}
\toprule
Split & 2 s & 6 s & 12 s & 24 s \\
\midrule
Training
& 0.021 & 0.034 & 0.045 & 0.066 \\
Validation
& 0.023 & 0.037 & 0.049 & 0.072 \\
Unseen test
& 0.022 & 0.036 & 0.047 & 0.070 \\
\bottomrule
\end{tabular}
\end{table}

\subsection{Comparison with affine and nonlinear predictors}
\label{subsec:edmddl_baselines}

EDMD-DL is compared with two learned affine predictors acting
directly on the same physical reduced state, that is,
\begin{equation}
\widetilde{\mathbf{x}}_{k+1}^r
\approx
\mathbf{a}_b
+\mathbf{A}_b\widetilde{\mathbf{x}}_k^r
+\mathbf{B}_b\widetilde{\mathbf{u}}_k,
\qquad b\in\{\mathrm{glob},\mathrm{loc}\}.
\label{eq:affine_baselines}
\end{equation}
The global predictor uses all training transitions, whereas
the local predictor is fitted by regularized least squares
near the nominal operating region,
$\mathbf{u}_{\mathrm{nom}}
=[0.0021,\;0.0099]^\top\,\mathrm{mol\,min^{-1}}$.
Among neighborhoods containing 5, 10, 20, 30 and 50\%
of the training transitions, validation selects 30\%
(8,100 transitions).

A nonlinear neural predictor provides an additional benchmark
on the same 14 physical coordinates. It combines a residual
state-transition network of size $16$--$64$--$64$--$14$
with a state-only output network of size
$14$--$64$--$64$--$9$, both using $\tanh$ hidden activations
and linear output layers.
The networks are trained jointly using recursive state and
output prediction errors over 12 steps, with the same data
partitions and scalings; model selection uses validation data only.

All predictors use the same unseen-test trajectories.
Each prediction window starts from the selected physical
descriptors extracted from the FOM state, with a single lifting
evaluation for EDMD-DL. Predictions evolve recursively under
the recorded inputs without further state correction.
The comparison therefore assesses the complete predictors,
including their output reconstruction maps, independently
of state-estimation errors.

\begin{figure}[!htb]
\centering
\includegraphics[width=0.8\columnwidth]
{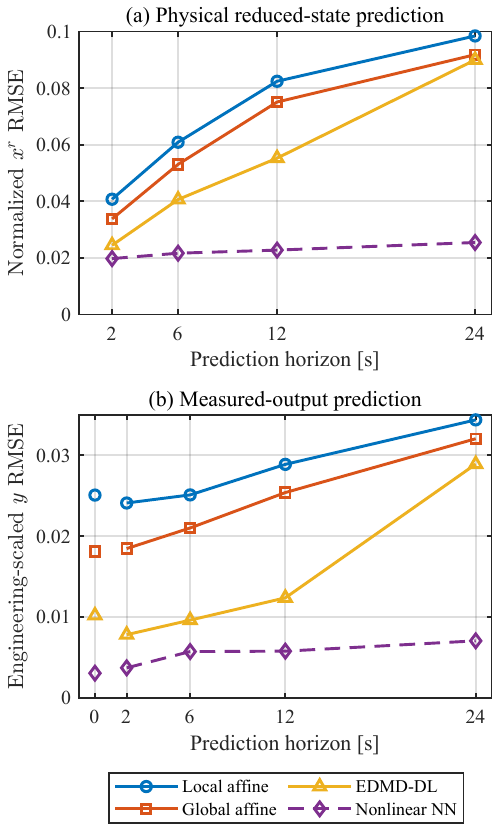}
\caption{Unseen-test prediction errors versus horizon:
(a) physical reduced state; (b) measured outputs.
The 0-s output errors correspond to instantaneous reconstruction.}
\label{fig:predictor_horizon_comparison}
\end{figure}

Table~\ref{tab:predictor_comparison} and
Fig.~\ref{fig:predictor_horizon_comparison}
compare the four predictors.
EDMD-DL reduces output RMSE relative to the global affine
predictor by more than 50\% at 2, 6 and 12~s.
The nonlinear neural predictor achieves the lowest aggregate
state and output errors at every reported prediction horizon,
with output RMSE of 0.0070 at 24~s compared with 0.0289 for
EDMD-DL. Its advantage persists over complete 180-s rollouts,
whereas the differences between EDMD-DL and the affine
predictors become smaller.
The 0-s output errors isolate reconstruction before dynamic
propagation, showing that part of the improvement already
arises from the output maps.

\begin{table*}[!htb]
\centering
\caption{Unseen-test RMSE of the four predictors.
Physical-state errors use standardized coordinates;
output errors use engineering-scaled coordinates.
The 180-s rollout errors aggregate all predicted samples,
rather than only the final instant.}
\label{tab:predictor_comparison}
\setlength{\tabcolsep}{4.5pt}
\resizebox{0.9\textwidth}{!}{%
\begin{tabular}{lccccccccccc}
\toprule
&
\multicolumn{4}{c}{$\mathbf{x}^r$ RMSE}
&
\multicolumn{5}{c}{$\mathbf{y}$ RMSE}
&
\multicolumn{2}{c}{180-s rollout}
\\
\cmidrule(lr){2-5}
\cmidrule(lr){6-10}
\cmidrule(lr){11-12}
Model
& 2 s & 6 s & 12 s & 24 s
& 0 s & 2 s & 6 s & 12 s & 24 s
& $\mathbf{x}^r$ & $\mathbf{y}$
\\
\midrule
Local affine
& 0.0407 & 0.0609 & 0.0824 & 0.0985
& 0.0251 & 0.0241 & 0.0251 & 0.0289 & 0.0344
& 0.0934 & 0.0326
\\
Global affine
& 0.0338 & 0.0530 & 0.0751 & 0.0918
& 0.0181 & 0.0185 & 0.0210 & 0.0254 & 0.0321
& 0.0874 & 0.0307
\\
EDMD-DL
& 0.0244 & 0.0406 & 0.0552 & 0.0900
& 0.0102 & 0.0078 & 0.0096 & 0.0124 & 0.0289
& 0.0861 & 0.0302
\\
Nonlinear NN
& 0.0197 & 0.0216 & 0.0227 & 0.0254
& 0.0030 & 0.0037 & 0.0057 & 0.0058 & 0.0070
& 0.0240 & 0.0066
\\
\bottomrule
\end{tabular}
}
\end{table*}

\begin{figure}[!htb]
\centering
\includegraphics[width=1.0\columnwidth]
{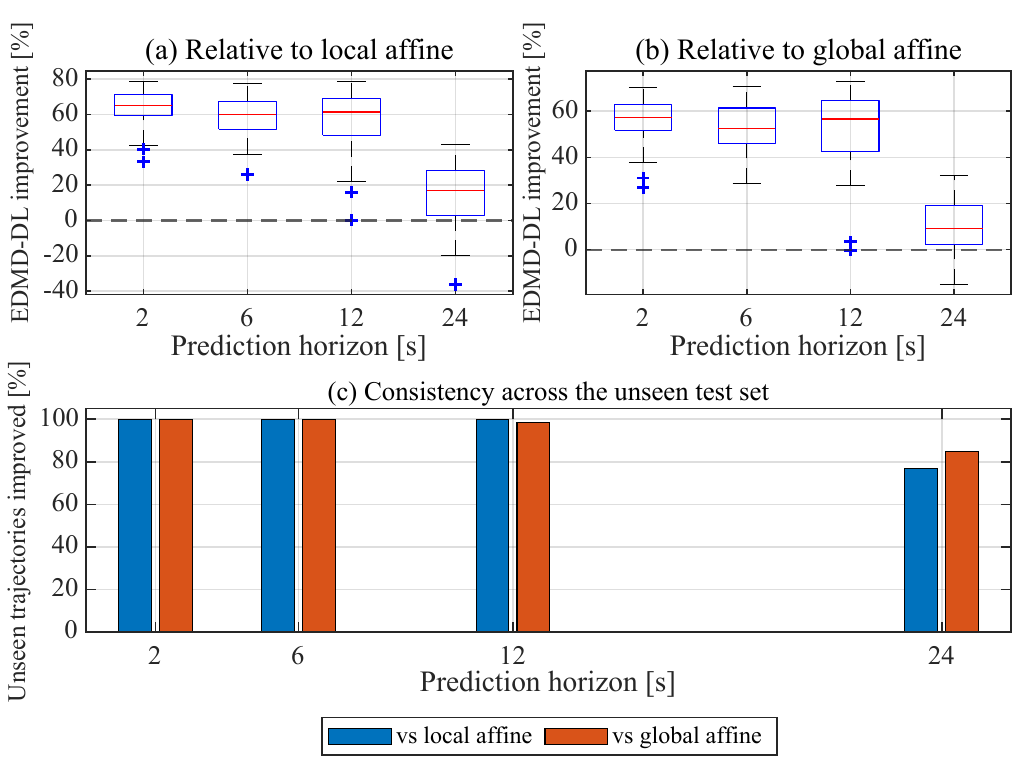}
\caption{Trajectory-wise output prediction improvements
of EDMD-DL over (a) the local and (b) the global affine
predictor. Positive values favor EDMD-DL.
(c) Percentage of the 60 unseen trajectories with lower
EDMD-DL output RMSE.}
\label{fig:test_improvement_distribution}
\end{figure}

Figure~\ref{fig:test_improvement_distribution} complements
the aggregate comparison by examining the consistency
of EDMD-DL improvements over the affine predictors.
For baseline $b$ and trajectory $j$, the output improvement is
\begin{equation}
I_b^{(j)}(h)
=
100\,
\frac{
E_{y,b}^{(j)}(h)
-
E_{y,\mathrm{EDMD-DL}}^{(j)}(h)
}{
E_{y,b}^{(j)}(h)
},
\label{eq:trajectory_improvement}
\end{equation}
where $E_y^{(j)}(h)$ pools output prediction errors within
trajectory $j$ at horizon step $h$.
Positive values favor EDMD-DL.
It outperforms the global affine predictor on all
60 trajectories at 2 and 6~s, on 98.3\% at 12~s,
and on 85.0\% at 24~s.
Against the local affine predictor, the improvement holds
for every trajectory at 2--12~s.
Thus, the short- and mid-horizon gains over the affine
models are consistent across the evaluated trajectories.

\subsection{Reconstruction of control-relevant quantities}
\label{subsec:edmddl_constraints}

The quantities defined in~\eqref{eq:control_relevant_vector}
are recovered in physical units through the affine map
\begin{equation}
\widehat{\mathbf{q}}_k
=
\mathbf{C}_q\mathbf{z}_k
=
\mathbf{c}_q+\bar{\mathbf{C}}_q\bar{\mathbf{z}}_k,
\qquad
\mathbf{C}_q=
[\mathbf{c}_q\;\bar{\mathbf{C}}_q].
\label{eq:q_reconstruction}
\end{equation}
The first three rows in~\eqref{eq:q_reconstruction} reuse the corresponding physical-output
maps; the remaining rows are fitted on training data with
the learned lifting held fixed. No direct input term is included, consistently with
$\mathbf{q}_k=\mathbf{h}_q(\mathbf{x}_k)$.

Table~\ref{tab:constraint_map} reports instantaneous
reconstruction errors obtained by lifting the FOM-derived
physical reduced states. The aggregate engineering-scaled
unseen-test RMSE is 0.0218.
Under recursive prediction, this error is 0.0329 at 2~s
and 0.0424 at 24~s, reflecting the additional effect of
propagating the lifted dynamics.
The minimum membrane driving force has the largest scaled
reconstruction error. Signed prediction errors for constraint assessment
are defined in Section~\ref{subsec:output_feedback_prediction_uncertainty}.

\begin{table}[!htbp]
\centering
\caption{Unseen-test reconstruction errors of the control-relevant quantities using the final learned lifting. Scale-normalized RMSE is expressed as a percentage of each
quantity's engineering scale, and physical errors retain the corresponding units.}
\label{tab:constraint_map}
\small
\resizebox{\columnwidth}{!}{%
\begin{tabular}{lccc}
\toprule
Quantity
& Scaled RMSE [\%]
& Physical RMSE
& Maximum absolute error \\
\midrule
$C_{\ce{CO},\mathrm{out}}$
& 2.09
& $2.93\times10^{-2}$
& $1.83\times10^{-1}$ \\

$C_{\ce{H2},\mathrm{out}}$
& 0.17
& $8.61\times10^{-3}$
& $5.96\times10^{-2}$ \\

$F_{\ce{H2},\mathrm{perm}}$
& 0.30
& $3.26\times10^{-7}$
& $2.51\times10^{-6}$ \\

$g_{\mathrm{mem},\min}$
& 4.72
& $1.86$
& $2.11\times10^{1}$ \\

$C_{\ce{H2O},\mathrm{out}}^{(1)}$
& 0.89
& $7.22\times10^{-2}$
& $6.64\times10^{-1}$ \\

$T_{\max}$
& 0.97
& $4.83\times10^{-3}$
& $1.04\times10^{-1}$ \\
\bottomrule
\end{tabular}%
}
\end{table}

\subsection{Computational performance}
\label{subsec:edmddl_computation}

Predictor execution times are measured in MATLAB\textsuperscript{\textregistered}
R2023a on an AMD Ryzen 5 3500U processor after numerical warm-up,
with input and state normalization performed beforehand.
The reduced predictors are benchmarked in the same session.
For 90-step rollouts (180~s), EDMD-DL evaluates its encoder only
at initialization, whereas the nonlinear neural predictor evaluates
its state-transition and output networks at every step.
Table~\ref{tab:computational_timing} shows a median rollout time
approximately 2.2 times lower for EDMD-DL.
The retained FOM benchmark uses five unseen-test trajectories,
\texttt{ode15s} with relative tolerance $10^{-4}$, and a 2-s
sampling interval.

\begin{table}[!htbp]
\centering
\caption{Execution times for 180-s rollouts: 300 repetitions per
reduced predictor and five previously timed FOM trajectories.
P95 denotes the 95th percentile; speed-up is the ratio of the
FOM median time to each predictor's median time.}
\label{tab:computational_timing}
\small
\begin{tabular}{lccc}
\toprule
Model & Median [ms] & P95 [ms] & Speed-up \\
\midrule
Local affine & 0.5141 & 1.1700 & $3.67\times10^{4}$ \\
Global affine & 0.5345 & 1.2293 & $3.53\times10^{4}$ \\
EDMD-DL & 2.1409 & 4.5426 & $8.82\times10^{3}$ \\
Nonlinear NN & 4.7533 & 9.1369 & $3.97\times10^{3}$ \\
FOM & 18877 & 22061 & 1.00 \\
\bottomrule
\end{tabular}
\end{table}

\section{Model-error characterization and lifted-state estimation}
\label{sec:model_error_estimation}

The final predictor is used to estimate the dynamic lifted
state $\bar{\mathbf z}_k$ from the available measurements.
For the FOM-derived lifted state, the scaled measurement satisfies
\begin{equation}
\widetilde{\mathbf y}^{\mathrm m}_k
=
\mathbf c_y
+\bar{\mathbf C}_y\bar{\mathbf z}^{\mathrm{FOM}}_k
+\mathbf e_{y,k}
+\mathbf v_k,
\label{eq:lifted_measurement_relation}
\end{equation}
where the superscript $\mathrm m$ denotes the noisy measurement, $\mathbf e_{y,k}$ is the output-reconstruction residual,
and $\mathbf v_k$ is the imposed measurement noise. This expression distinguishes output-reconstruction error
from measurement noise while retaining an affine dependence
on the lifted state.

\subsection{Empirical characterization of the predictor error}
\label{subsec:empirical_model_error}

For estimator design, the one-step defect
in~\eqref{eq:closure_residual} is denoted by $\mathbf w_k$
and evaluated with the final predictor, that is,
\begin{equation}
\mathbf w_k
=
\bar{\mathbf z}_{k+1}^{\mathrm{FOM}}
-
\left(
\mathbf a
+\mathbf A\bar{\mathbf z}_k^{\mathrm{FOM}}
+\mathbf B\widetilde{\mathbf u}_k
\right),
\label{eq:lifted_model_defect}
\end{equation}
where $\bar{\mathbf z}_k^{\mathrm{FOM}}$ is obtained by
lifting the physical reduced state extracted from the FOM.

\begin{figure}[!htb]
\centering
\includegraphics[width=1.0\columnwidth]{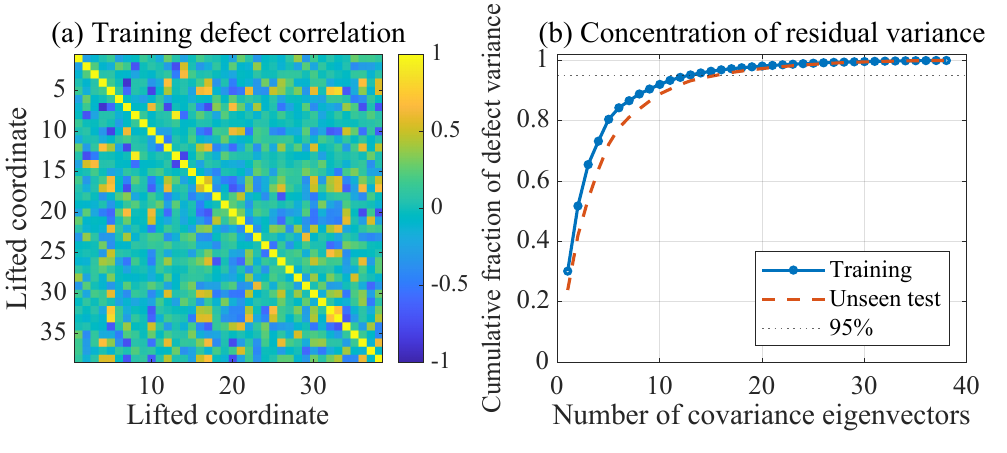}
\caption{Final-predictor defect structure:
(a) cross-coordinate correlations on training data;
(b) cumulative fraction of defect variance captured by
covariance eigenvectors, ordered by decreasing eigenvalue.}
\label{fig:r05_model_error_structure}
\end{figure}

The training defects exhibit temporal dependence, with a
maximum absolute autocorrelation of 0.478 over lags one
to three. The off-diagonal covariance norm is 76.6\%
of the full covariance norm, motivating retention of
cross-coordinate information in estimator tuning.
The corresponding unseen-test values are 0.432 and 70.8\%,
respectively. Figure~\ref{fig:r05_model_error_structure}(a) shows correlations
between defects in different lifted coordinates, while panel~(b)
shows how their variance concentrates along joint directions:
13 training and 16 unseen-test covariance eigenvectors capture
95\% of the respective variances. Retaining the full covariance
preserves these cross-coordinate relationships, which a diagonal
approximation would discard.

Let
\begin{equation}
\widehat{\mathbf Q}_{\mathrm{emp}}
=
\operatorname{cov}(\mathbf w_k)
\end{equation}
be the centered covariance computed from training transitions. Adding the training mean defect to the filter prediction changed
the validation state RMSE by less than 0.6\%, without improvement;
no additional mean correction is therefore applied. The filter uses
\begin{equation}
\mathbf Q_{\mathrm{KF}}
=
0.99\,\widehat{\mathbf Q}_{\mathrm{emp}}
+
0.01\,\operatorname{Diag}
\left(
\operatorname{diag}
(\widehat{\mathbf Q}_{\mathrm{emp}})
\right),
\label{eq:Q_kf}
\end{equation}
where $\operatorname{diag}$ extracts the diagonal and
$\operatorname{Diag}$ constructs a diagonal matrix. The shrinkage weight of 0.01 is a mild regularization choice: it preserves the individual variances while reducing off-diagonal covariances by 1\%. This shrinkage retains the cross-coordinate structure
while reducing the positive-eigenvalue condition number
from approximately $2.85\times10^4$ to $7.07\times10^2$.
Validation retained a global covariance multiplier of one.
The resulting covariance provides empirical filter tuning,
without assuming that the observed defects are independent
Gaussian noise.

\subsection{Lifted-state Kalman filter}
\label{subsec:lifted_state_kf}

The affine predictor and measurement map allow a linear Kalman filter (KF) to operate directly on the dynamic lifted coordinates.
The prediction step is
\begin{subequations}
\begin{align}
\widehat{\bar{\mathbf z}}_{k|k-1}
&=\mathbf a+\mathbf A\widehat{\bar{\mathbf z}}_{k-1|k-1}
+\mathbf B\widetilde{\mathbf u}_{k-1},
\label{eq:kf_state_prediction}\\
\mathbf P_{k|k-1}
&=\mathbf A\mathbf P_{k-1|k-1}\mathbf A^\top
+\mathbf Q_{\mathrm{KF}},
\label{eq:kf_covariance_prediction}
\end{align}
\end{subequations}
followed by the measurement update
\begin{subequations}
\begin{align}
\mathbf S_k
&=\bar{\mathbf C}_y\mathbf P_{k|k-1}\bar{\mathbf C}_y^\top
+\mathbf R_{\mathrm{KF}},
\label{eq:kf_innovation_covariance}\\
\mathbf L_k
&=\mathbf P_{k|k-1}\bar{\mathbf C}_y^\top\mathbf S_k^{-1},
\label{eq:kf_gain}\\
\widehat{\bar{\mathbf z}}_{k|k}
&=\widehat{\bar{\mathbf z}}_{k|k-1}
+\mathbf L_k\left[
\widetilde{\mathbf y}^{\mathrm m}_k-\mathbf c_y
-\bar{\mathbf C}_y\widehat{\bar{\mathbf z}}_{k|k-1}\right],
\label{eq:kf_update}\\
\mathbf P_{k|k}
&=(\mathbf I-\mathbf L_k\bar{\mathbf C}_y)
\mathbf P_{k|k-1}
(\mathbf I-\mathbf L_k\bar{\mathbf C}_y)^\top +\mathbf L_k\mathbf R_{\mathrm{KF}}\mathbf L_k^\top.
\label{eq:kf_covariance_update}
\end{align}
\end{subequations}
Here, $\mathbf P\in\mathbb R^{(n_z-1)\times(n_z-1)}$
denotes the filter error-covariance matrix,
$\mathbf S_k\in\mathbb R^{n_y\times n_y}$ the innovation
covariance,
$\mathbf R_{\mathrm{KF}}\in\mathbb R^{n_y\times n_y}$
the measurement-noise covariance adopted by the filter, and
$\mathbf L_k\in\mathbb R^{(n_z-1)\times n_y}$ the Kalman gain. The posterior covariance is updated in Joseph form~\eqref{eq:kf_covariance_update}~\citep{BucyJoseph1968}. The reduced-state estimate is recovered using the fixed map
\begin{equation}
\widehat{\mathbf x}_{k|k}^{r}
=\boldsymbol\mu_x+
\mathbf S_x\mathbf C_x\widehat{\bar{\mathbf z}}_{k|k}.
\end{equation}

Observability diagnostics assess whether measurement histories
can distinguish the lifted-state directions under known inputs.
For $N_o$ consecutive measurement samples, define
\begin{subequations}
\begin{align}
\boldsymbol{\mathcal O}_{N_o}
&=
\operatorname{col}\left(
\bar{\mathbf C}_y,
\bar{\mathbf C}_y\mathbf A,
\ldots,
\bar{\mathbf C}_y\mathbf A^{N_o-1}
\right), \label{eq:observability}
\\
\mathbf W_o(N_o)
&=
\boldsymbol{\mathcal O}_{N_o}^{\top}
\boldsymbol{\mathcal O}_{N_o}.
\label{eq:gramian}
\end{align}
\end{subequations}

\begin{figure}[!htb]
\centering
\includegraphics[width=1.0\columnwidth]{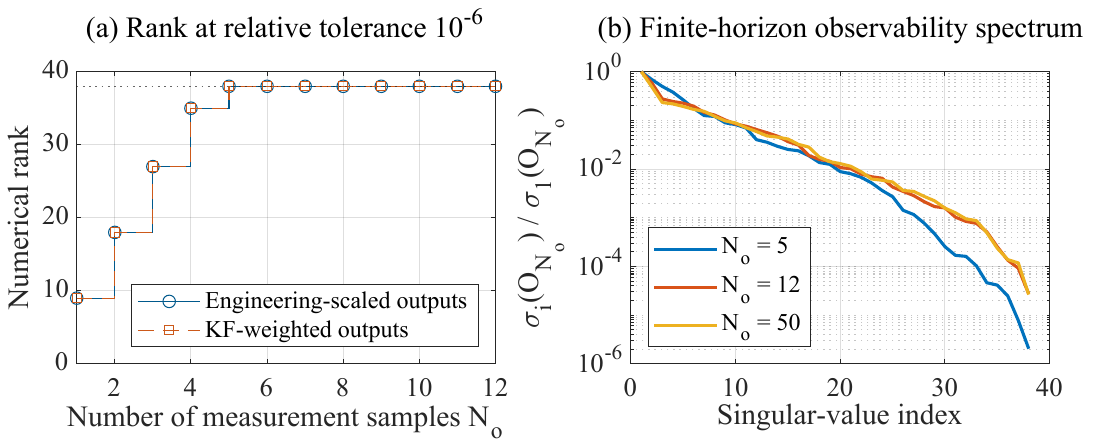}
\caption{Lifted-state observability diagnostics:
(a) numerical rank at relative tolerance $10^{-6}$, with and
without estimator output weighting;
(b) normalized singular values of the unweighted matrix. Besides, $N_o$ measurement samples span $(N_o-1)T_s$.}
\label{fig:r05_observability}
\end{figure}

The Gramian~\eqref{eq:gramian} quantifies the sensitivity of the predicted output
history to changes in the initial lifted state.
The observability matrix~\eqref{eq:observability} reaches numerical rank 38 with
$N_o=5$ samples spanning 8~s, indicating that all dynamic lifted
directions are distinguishable within the identified predictor
at the tested relative singular-value tolerances
of $10^{-10}$, $10^{-8}$ and $10^{-6}$. Figure~\ref{fig:r05_observability} shows the rank and singular-value
diagnostics. The condition number decreases from approximately
$4.88\times10^5$ at $N_o=5$ to $3.65\times10^4$ at $N_o=12$,
indicating improved conditioning over the longer window.
Full numerical rank is also retained when each output block
is weighted by $\mathbf R_{\mathrm{KF}}^{-1/2}$.

\begin{figure*}[!htb]
\centering
\includegraphics[width=0.8\textwidth]
{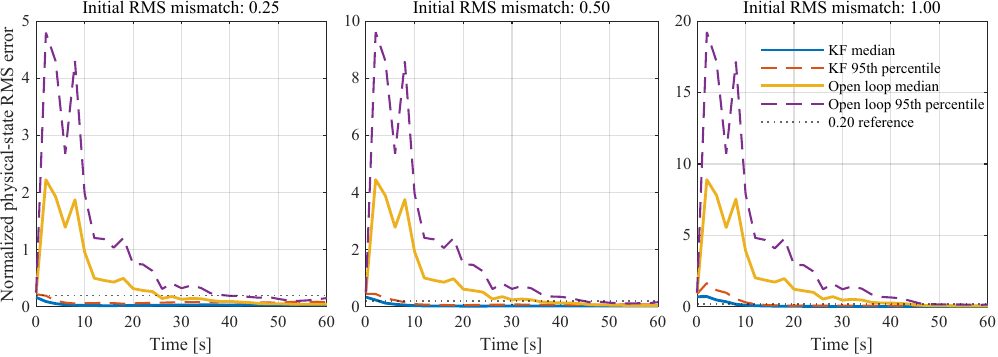}
\caption{Initial-mismatch correction under noise-free validation
measurements, shown over the first 60~s. Solid and dashed curves
denote the median and 95th percentile of the standardized physical-state
RMS error across trajectories. KF and open-loop predictions start from
identical perturbed lifted states; the dotted line marks the dimensionless RMS-error threshold of 0.20 used to assess recovery time.}
\label{fig:kf_initial_mismatch_convergence}
\end{figure*}

Initial estimates are constructed by perturbing the standardized
physical reduced state and applying the lifting.
The initial covariance is mapped through the lifting Jacobian.
Figure~\ref{fig:kf_initial_mismatch_convergence} compares the filter
with open-loop propagation from identical initial perturbations. Here, open-loop propagation denotes prediction without measurement updates. This noise-free validation experiment uses
$\mathbf R_{\mathrm{KF}}=10^{-8}\mathbf I_{n_y}$ as a numerical
floor and illustrates the correction provided by measurement updates. Unlike this controlled-error test, closed-loop startup uses a
training-mean initial guess, optionally perturbed, without
accessing the true plant state.

The subsequent robustness study adds zero-mean Gaussian measurement
noise with standard deviation $\sigma_y=0.025$ in each
engineering-scaled output. To reduce the influence of mismatch
in the permeated-hydrogen output map, the filter uses
\begin{equation}
\mathbf R_{\mathrm{KF}}
=\sigma_y^2\operatorname{Diag}(1,1,1,1,1,1,1,1,25).
\label{eq:robust_y9_weight}
\end{equation}
The factor 25 was retained as a validation-based compromise
between nominal accuracy and reduced sensitivity to membrane
mismatch, while retaining all nine outputs.
The imposed noise variance remains $\sigma_y^2$ in every
output component. The reconstruction residual contributes
to the innovation but is not assigned a separate covariance;
Gaussianity is not assumed for the model defect.

\subsection{Estimation performance under initialization error and model mismatch}
\label{subsec:kf_performance}

In the noise-free initialization study
(Fig.~\ref{fig:kf_initial_mismatch_convergence}), an initial
standardized physical-state RMS mismatch of 1.0 is corrected
more rapidly with measurement feedback: the median time for
the RMS error to remain below 0.20 decreases from 46~s
in open loop to 8~s with the KF. Beyond approximately 20~s,
the estimation error becomes weakly dependent on the
initial mismatch magnitude.

The final estimator is evaluated without further tuning on
ten unseen-test trajectories, with ten measurement-noise
realizations per trajectory and scenario. Each run starts
from an RMS mismatch of 1.0 and uses $\sigma_y=0.025$
with~\eqref{eq:robust_y9_weight}. The scenarios comprise
nominal operation, reductions in catalyst activity (10\%),
membrane permeability (20\%) and heat-transfer effectiveness
(10\%), and their combination.
For each noise realization, RMSE is pooled over the ten
trajectories at $t\geq20$~s and then averaged across
the ten realizations.

Table~\ref{tab:kf_final_test} shows lower aggregate
state, output and control-relevant errors with the KF
than with open-loop propagation in every evaluated scenario.
Catalyst and heat-transfer degradation nevertheless leave
larger internal-state errors, showing that output accuracy
alone does not establish accurate recovery of all
internal coordinates.

\begin{table*}[!htb]
\centering
\caption{Unseen-test estimation RMSE at $t\geq20$~s:
KF versus open-loop propagation (OL).
State errors are standardized; output and control-relevant
errors are engineering scaled. Here, $t_{99}$ denotes the 99th percentile of KF execution time. Both methods use identical initial perturbations.}
\label{tab:kf_final_test}
\resizebox{0.9\textwidth}{!}{%
\begin{tabular}{lccccccc}
\toprule
Scenario
&
$E_x^{\mathrm{KF}}$
&
$E_x^{\mathrm{OL}}$
&
$E_y^{\mathrm{KF}}$
&
$E_y^{\mathrm{OL}}$
&
$E_q^{\mathrm{KF}}$
&
$E_q^{\mathrm{OL}}$
&
$t_{99}$ [ms]
\\
\midrule
Nominal
& 0.0666 & 0.3294 & 0.0112 & 0.2849 & 0.0353 & 0.2854 & 0.694
\\
Catalyst activity $-10\%$
& 0.4077 & 0.5209 & 0.0365 & 0.2868 & 0.0466 & 0.2858 & 0.541
\\
Membrane permeability $-20\%$
& 0.0876 & 0.3299 & 0.1416 & 0.3214 & 0.1629 & 0.3304 & 0.617
\\
Heat transfer $-10\%$
& 0.7223 & 0.8060 & 0.0546 & 0.2901 & 0.0411 & 0.2869 & 0.422
\\
Combined degradation
& 0.5751 & 0.6616 & 0.1333 & 0.3174 & 0.1627 & 0.3302 & 0.515
\\
\bottomrule
\end{tabular}%
}
\end{table*}

The ninth-component weighting in~\eqref{eq:robust_y9_weight}
limits the effect of membrane-related output mismatch on
the state update. Under membrane degradation, increasing
$[\mathbf R_{\mathrm{KF}}]_{9,9}$ from $\sigma_y^2$
to $25\sigma_y^2$ reduces the validation state RMSE
from 0.4448 to 0.0923 while retaining all nine measurements.
The final configuration achieves 0.0876 on unseen-test data. The 99th percentile of KF execution time remains below 0.7~ms in all evaluated scenarios, well within the
2-s sampling interval.

\subsection{Output-feedback prediction-error characterization for MPC}
\label{subsec:output_feedback_prediction_uncertainty}

To assess predictions initialized from the estimated state,
the predictor is propagated from the KF posterior
$\widehat{\bar{\mathbf z}}_{k|k}$.
The study uses the same ten unseen-test trajectories and
ten noise realizations per trajectory, with prediction windows
starting at $t\geq20$~s. Predictions initialized from the
FOM-derived lifted state use identical starting times and
future inputs, isolating the effect of estimated initialization.

\begin{figure*}[!htb]
\centering
\includegraphics[width=0.8\textwidth]
{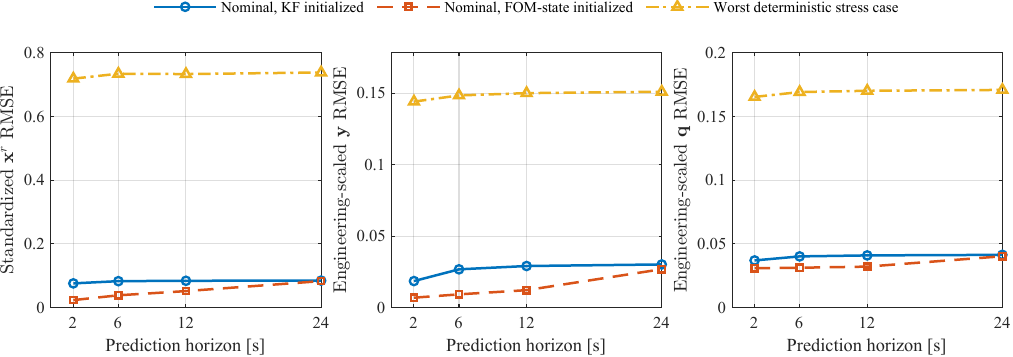}
\caption{Prediction errors versus horizon under KF and
FOM-state initialization. The stress curve gives the largest
aggregate KF-initialized RMSE at each horizon among the
evaluated nominal and plant-model mismatch scenarios.}
\label{fig:output_feedback_horizon_uncertainty}
\end{figure*}

Figure~\ref{fig:output_feedback_horizon_uncertainty} compares
both initialization strategies and the largest aggregate
KF-initialized errors across the evaluated mismatch scenarios.
At 24~s, nominal KF-initialized RMSE values are 0.0847
for the standardized physical state, 0.0302 for the
engineering-scaled outputs and 0.0414 for the
engineering-scaled control-relevant quantities.

For constraint assessment, prediction errors are retained
separately for each control-relevant quantity
\begin{equation}
\mathbf e_{q,k+h|k}
=
\mathbf q_{k+h}^{\mathrm{FOM}}
-
\widehat{\mathbf q}_{k+h|k}.
\label{eq:q_prediction_error}
\end{equation}
Negative errors indicate overprediction, relevant to lower-bound
constraints, whereas positive errors indicate underprediction,
relevant to upper-bound constraints.
These errors provide empirical constraint diagnostics,
not probabilistic guarantees.

\section{Output-feedback MPC}
\label{sec:koopman_mpc}

At each sampling instant, the KF posterior $\widehat{\bar{\mathbf z}}_{k|k}$ initializes the MPC
predictions. The predictor and estimator remain fixed;
the controller optimizes the inlet-flow increments subject to constraints.

\subsection{Regulated-output bias compensation}
\label{subsec:mpc_offset_compensation}

To mitigate persistent hydrogen-flow mismatch, an empirical
controller-side correction, supported by closed-loop validation,
is updated from the prior innovation as follows:
\begin{align}
\nu_k
&=
\widetilde y^{\mathrm m}_{9,k}
-
\left(
c_{y,9}
+
\bar{\mathbf C}_{y,9}
\widehat{\bar{\mathbf z}}_{k|k-1}
\right),
\label{eq:mpc_prior_innovation}
\\
\widehat d_k
&=
0.9\,\widehat d_{k-1}+0.1\,\nu_k,
\label{eq:mpc_disturbance_observer}
\end{align}
where $\bar{\mathbf C}_{y,9}$ denotes the ninth row
of the output map. The estimate is held constant over
the prediction horizon and added to the regulated-output
prediction
\begin{equation}
\widehat{\widetilde y}^{\mathrm{MPC}}_{9,k+i|k}
=
c_{y,9}
+
\bar{\mathbf C}_{y,9}
\widehat{\bar{\mathbf z}}_{k+i|k}
+
\widehat d_k.
\label{eq:mpc_bias_corrected_output}
\end{equation}
The superscript $\mathrm{MPC}$ denotes the bias-corrected hydrogen-flow prediction used only in the tracking cost, leaving the predictor and KF unchanged. The update gain of 0.1 was selected during controller validation to balance bias correction against measurement-noise sensitivity and input activity.

\subsection{Finite-horizon quadratic program (QP)}
\label{subsec:mpc_qp}

The decision variables are the physical input increments
and nonnegative slacks for the membrane-driving-force constraint, that is,
\begin{equation*}
\Delta\mathbf U_k
=
\operatorname{col}_{i=0}^{N_c-1}
\left(\Delta\mathbf u_{k+i|k}\right),
\qquad
\boldsymbol{\delta}_k
=
\operatorname{col}_{i=1}^{N_p}
\left(\delta_{k+i|k}\right),
\end{equation*}
where $N_c$ and $N_p$ denote the control and prediction horizons,
respectively, expressed in sampling steps. The input sequence is constructed recursively as
\begin{equation*}
\mathbf u_{k+i|k}
=
\mathbf u_{k+i-1|k}
+
\Delta\mathbf u_{k+i|k},
\qquad
\mathbf u_{k-1|k}=\mathbf u_{k-1},
\end{equation*}
with $\Delta\mathbf u_{k+i|k}=\mathbf 0$ for $i\geq N_c$. At startup, the previous input is initialized to the nominal inlet flows.

For the move penalty, increments are normalized by
the admissible actuator spans, i.e.,
\begin{equation*}
\Delta\mathbf v_{k+i|k}
=
\mathbf S_\Delta^{-1}\Delta\mathbf u_{k+i|k},
\qquad
\mathbf S_\Delta
=
\operatorname{Diag}
\left(\mathbf u^{\max}-\mathbf u^{\min}\right).
\end{equation*}
This normalization is different from the training-based
input scaling used by the predictor,
$\widetilde{\mathbf u}_{k+i|k}
=\mathbf S_u^{-1}
(\mathbf u_{k+i|k}-\boldsymbol{\mu}_u)$.

The finite-horizon objective is
\begin{equation}
\begin{aligned}
J_k={}&
\sum_{i=1}^{N_p}
Q_y
\left(
\widehat{\widetilde y}^{\mathrm{MPC}}_{9,k+i|k}
-
\widetilde y^{\mathrm{sp}}_{9,k}
\right)^2
\\
&+
\sum_{i=0}^{N_c-1}
\Delta\mathbf v_{k+i|k}^{\top}
\mathbf R_{\Delta u}
\Delta\mathbf v_{k+i|k}
+
\rho_\delta
\sum_{i=1}^{N_p}
\left(
\frac{\delta_{k+i|k}}{s_{q,4}}
\right)^2,
\end{aligned}
\label{eq:mpc_cost}
\end{equation}
where $Q_y>0$ weights the regulated-output tracking error,
$\mathbf R_{\Delta u}\succ0$ penalizes scaled input increments, $\widetilde y^{\mathrm{sp}}_{9,k}
=(y^{\mathrm{sp}}_{9,k}-\mu_{y,9})/s_{y,9}$
is the current scaled hydrogen-flow setpoint, 
and $\rho_\delta>0$ penalizes membrane-constraint relaxation. Future reference values are assumed unavailable,
so the current setpoint is held constant over the prediction horizon. The membrane slacks are expressed in physical units
and normalized by the engineering scale
$s_{q,4}=39.5254\,\sqrt{\mathrm{Pa}}$
to obtain a dimensionless penalty.

Using
$\mathcal I_p=\{0,\ldots,N_p-1\}$,
$\mathcal I_c=\{0,\ldots,N_c-1\}$, and
$\mathcal I_q=\{1,\ldots,N_p\}$,
the control problem is
\begin{equation}
\begin{aligned}
\left(
\Delta\mathbf U_k^\star,
\boldsymbol{\delta}_k^\star
\right)
={}&
\arg\min_{\Delta\mathbf U_k,\,
          \boldsymbol{\delta}_k\geq\mathbf 0}
J_k
\\
\text{s.t.}\quad
&
\widehat{\bar{\mathbf z}}_{k+i+1|k}
=
\mathbf a
+
\mathbf A\widehat{\bar{\mathbf z}}_{k+i|k}
+
\mathbf B\widetilde{\mathbf u}_{k+i|k},
&& i\in\mathcal I_p,
\\
&
\mathbf u^{\min}
\leq
\mathbf u_{k+i|k}
\leq
\mathbf u^{\max},
&& i\in\mathcal I_p,
\\
&
-\Delta\mathbf u^{\max}
\leq
\Delta\mathbf u_{k+i|k}
\leq
\Delta\mathbf u^{\max},
&& i\in\mathcal I_c,
\\
&
F_{\ce{H2O},\mathrm{in},k+i|k}
-
4F_{\ce{C2H5OH},\mathrm{in},k+i|k}
\geq0,
&& i\in\mathcal I_p,
\\
&
\widehat q_{4,k+i|k}
+
\delta_{k+i|k}
\geq0,
&& i\in\mathcal I_q.
\end{aligned}
\label{eq:mpc_qp}
\end{equation}
The coefficient 4 follows from $S/C\geq2$ and the two
carbon atoms per ethanol molecule. The dynamics start from the KF posterior, and
$\widehat q_{4,k+i|k}
=c_{q,4}+\bar{\mathbf C}_{q,4}
\widehat{\bar{\mathbf z}}_{k+i|k}$
is the predicted minimum membrane driving force
in physical units.

The hard feed bounds are those specified in
Section~\ref{sec:process_problem}.
The increment limits are 10\% of each admissible
actuator span per sampling interval, that is,
\begin{equation*}
\Delta\mathbf u^{\max}
=
\begin{bmatrix}
6.0\times10^{-5}\\
2.1\times10^{-4}
\end{bmatrix}
\,\mathrm{mol\,min^{-1}},
\end{equation*}
in ethanol-water order.
The feed-composition inequality enforces $S/C\geq2$. The soft constraint on $\widehat q_4$ penalizes predicted
membrane-driving-force violations; actual constraint satisfaction
is assessed separately using the FOM. The remaining components of $\mathbf q$ support
reconstruction assessment and monitoring.

The controller uses $T_s=2$~s, $N_p=12$, $N_c=6$, $Q_y=1$, $\mathbf R_{\Delta u}=\mathbf I_2$, and $\rho_\delta=10^4$. The horizons and move penalty reflect a validation-based compromise between tracking, input smoothness and computational cost. Condensing the affine predictions yields a strictly
convex QP with 24 decision variables:
12 input increments and 12 slacks.
For a previous input satisfying the hard feed constraints,
zero increments and sufficiently large slacks provide
a feasible point for finite predictions; the positive-definite
move and slack penalties ensure a unique optimizer.

Only the first optimal input is applied, i.e.,
\begin{equation}
\mathbf u_k
=
\mathbf u_{k-1}
+
\Delta\mathbf u_{k|k}^{\star},
\label{eq:mpc_receding_horizon}
\end{equation}
and the optimization is repeated after the next measurement update, following the standard receding-horizon
strategy. The horizons and weights remain fixed across
the assessment, without terminal ingredients.

\subsection{Closed-loop tracking, monitoring and constraint handling}
\label{subsec:mpc_closed_loop_results}

\begin{figure}[!htb]
 \centering
\includegraphics[width=\columnwidth]{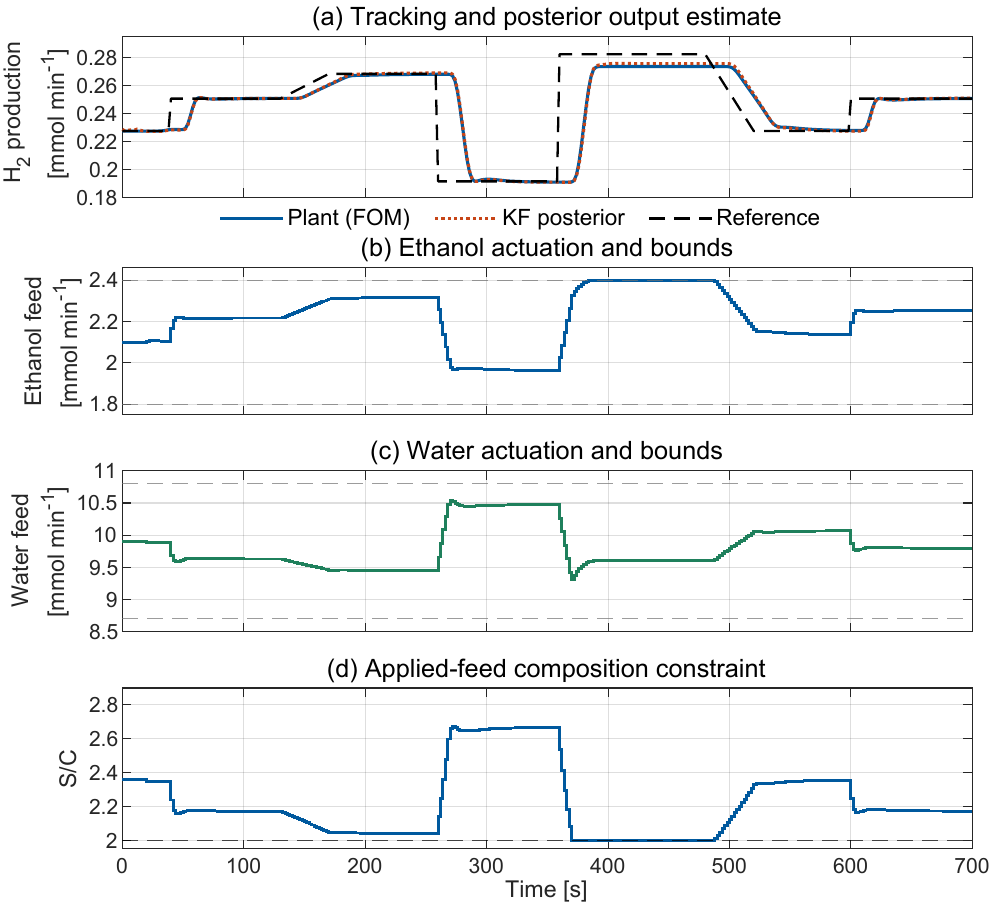}
 \caption{Nominal closed-loop response to a mixed reference
 profile. Panels show hydrogen production, its posterior
 estimate and reference; inlet flows and their bounds;
 and the applied steam-to-carbon ratio.
 No reference preview or measurement noise is used. The posterior estimate is reconstructed after the
 measurement update.}
 \label{fig:mpc_nominal_tracking}
\end{figure}

The following closed-loop assessments use the complete
output-feedback architecture, including the regulated-output
bias compensation in
Section~\ref{subsec:mpc_offset_compensation}. Figure~\ref{fig:mpc_nominal_tracking} illustrates nominal
operation over a 700-s reference profile containing steps,
ramps and a high-demand interval. Coordinated feed adjustments
track the changing demand until the ethanol upper bound
and minimum steam-to-carbon ratio become active.
Tracking resumes as demand decreases.

\begin{figure}[!ht]
 \centering
 \includegraphics[width=\columnwidth]{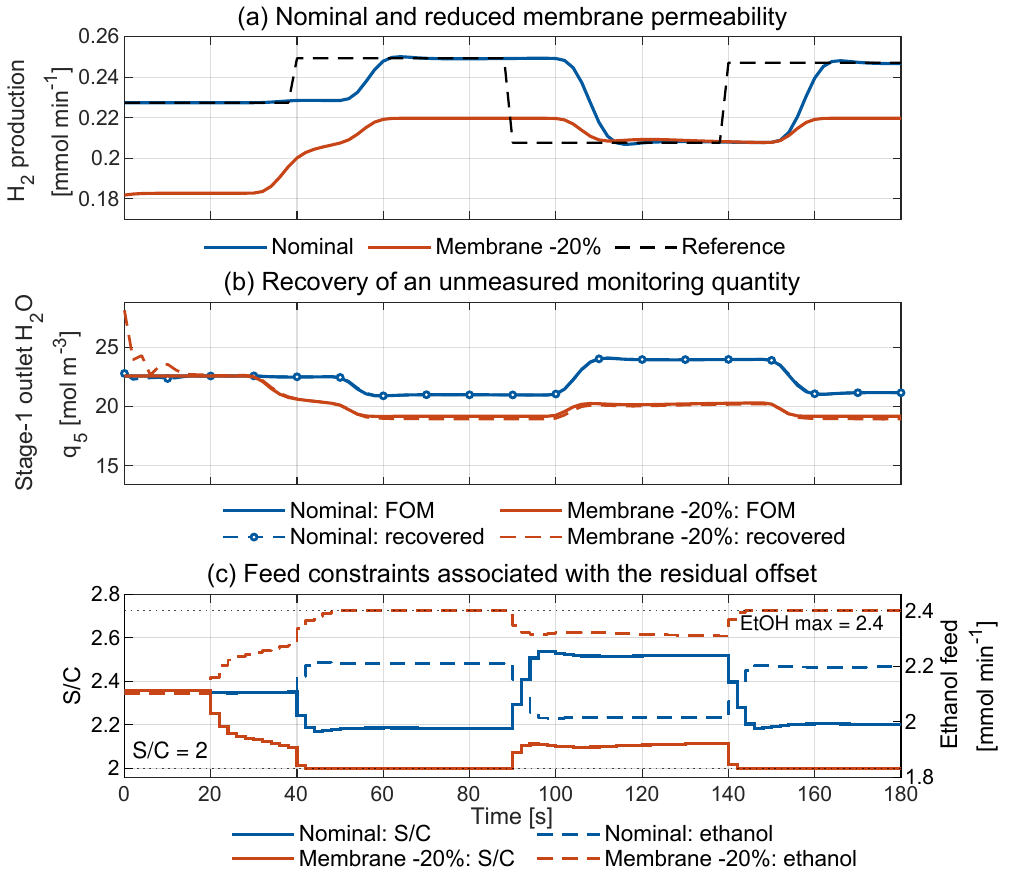}
 \caption{Nominal and membrane-degraded responses to a
 common reference profile, without added measurement noise.
 (a) Hydrogen production and reference.
 (b) FOM and estimated stage-1 outlet water concentration.
 (c) Applied S/C ratio (solid, left axis) and ethanol
 feed (dashed, right axis), with their limits.
 Colors identify the plant scenario.
 Control starts at 20 s.}
 \label{fig:mpc_mismatch}
\end{figure}

Figure~\ref{fig:mpc_mismatch} compares nominal operation
and a 20\% reduction in membrane permeability using the same
controller and estimator. Reference offsets from nominal
are $+0.20$, $-0.18$ and $+0.18$ in engineering-scaled
coordinates, introduced at 40, 90 and 140 s.
The nominal response follows the reference, whereas
membrane degradation produces residual tracking error
during intervals of active feed constraints.
At $S/C=2$, increasing ethanol requires a corresponding
increase in water; the ethanol upper bound limits
further adjustment along the observed trajectory. Output-bias compensation corrects the tracking prediction
but cannot overcome the imposed feed limits.

Figure~\ref{fig:mpc_mismatch}(b) demonstrates an additional
outcome of the integrated methodology: online recovery of
$q_5=C_{\ce{H2O},\mathrm{out}}^{(1)}$, an internal quantity
that is neither directly measured nor included among the
selected physical-state coordinates.
Its estimate is obtained from the filtered lifted state as follows:
\begin{equation}
 \widehat q_{5,k}
 =
 c_{q,5}
 +
 \bar{\mathbf C}_{q,5}
 \widehat{\bar{\mathbf z}}_{k|k}.
 \label{eq:mpc_q5_monitoring}
\end{equation}
For $t\geq20$~s, the RMSE relative to the FOM is
0.0259 and 0.1658~$\mathrm{mol\,m^{-3}}$
in the nominal and degraded cases, respectively.
The recovered trajectories capture the internal response
under both operating conditions, including membrane-permeability mismatch.

A ten-case assessment additionally considers measurement
noise, initialization error and structured plant-model
mismatch. Tracking remains close to nominal performance
except in membrane-permeability reduction cases, where residual errors
increase with feed-constraint activity. The evaluation protocol and performance metrics are reported in~\ref{app:closed_loop_protocol}. Across the ten scenarios, the sampled FOM membrane driving force remained positive, with a minimum of $72.63\,\sqrt{\mathrm{Pa}}$, and all prediction slacks were zero.

Improved prediction accuracy does not necessarily
translate into better closed-loop performance. The more accurate nonlinear neural predictor yields similar
tracking at higher computational cost (\ref{app:neural_closed_loop}). Feedback and bias compensation can attenuate differences
between predictors, as observed in Koopman-based
MPC~\citep{Lawrynczuk2024}. \citet{KordaMezic2018} reported comparable
tracking without output constraints but a clear advantage
over local linearization in a separate constrained example.
These findings highlight the distinction between predictive
accuracy and control performance, examined theoretically
by \citet{GrosZanon2020} and illustrated in thermal-storage
control by \citet{WangEtAl2024PredictionControl}.

\subsection{Online computational performance}
\label{subsec:mpc_computation}

Computations use MATLAB\textsuperscript{\textregistered} R2023a on an AMD Ryzen 5 3500U
processor. QPs are solved with \texttt{quadprog}
(active-set), at most 150 iterations, and default
constraint, optimality and step tolerances of $10^{-8}$.
Each solve starts from zero input increments and
nonnegative membrane slacks, without reusing the previous
solution. Acceptance requires \texttt{exitflag} $>0$ and a
nonempty, finite solution; otherwise, the previous input
is retained within its bounds.

Reported times sum the separately timed KF prediction
and update, bias update, and QP construction and solution,
excluding FOM integration and auxiliary operations.
Each scenario contributes 80 consecutive executions at
$t=20,22,\ldots,178$~s, with no further QP at 180~s
and no dedicated QP warm-up. Percentiles are computed
per scenario, without pooling scenarios.

Across the ten-case assessment, the largest scenario-wise
99th percentile is 46.61~ms and the maximum is 60.74~ms
(3.04\% of the sampling interval). The additional
membrane-degradation run in Fig.~\ref{fig:mpc_mismatch}
has a median of 5.74~ms over its 80 executions.

\section{Conclusions and future work}
\label{sec:conclusions}

This work presented a systematic methodology for translating nonlinear distributed-parameter models into constrained output-feedback model predictive control (MPC) with a single convex quadratic program (QP) per sampling instant. The workflow coordinates physical-state selection,
learned prediction, model-error characterization and state
estimation around available measurements, manipulated inputs,
operational constraints and online computational time.
Its contribution lies in aligning these design decisions
and validating their integration, with ethanol steam reforming
and membrane hydrogen separation as the application.

The closed-loop results demonstrate the feasibility of this
approach from a high-dimensional nonlinear model to reference
tracking and constraint handling with low typical online
computational cost relative to the sampling interval.
The same representation also supports internal monitoring
through fixed maps that recover operational quantities beyond
the measured outputs and selected physical-state coordinates. These findings support the methodology within the investigated
simulation domain.

Formal nonlinear closed-loop guarantees remain outside the
present scope. Future work will investigate joint bounds on estimation, lifted-dynamics and operational-quantity reconstruction
errors to support constraint tightening and the analysis of recursive feasibility and closed-loop stability under explicit assumptions. A complementary direction is to assess state-input
product observables and bilinear predictors, quantifying their
accuracy-computation trade-off relative to the present affine QP formulation. Experimental validation with the available
instrumentation and target control hardware will complement
these theoretical developments.










\section*{Acknowledgment}
\sloppy
This study received support from the Ag\`encia de Gesti\'{o} d'Ajuts Universitaris i de Recerca (AGAUR), Departament de Recerca i Universitats, Generalitat de Catalunya i del Fons Social Europeu Plus (ajut 2023-FISDU-00160), the project I-LINK 2025 from CSIC (ILINK25097), and the Spanish project SEAMLESS: Sustainable learning-based Management of Multi-resource Large-scale Systems (ref. PID2023-148840OB-I00), funded by MCIN/AEI/10.13039/501100011033/FEDER, UE. 

\appendix
\section{Scaling and implementation details}
\label{app:implementation_details}

Table~\ref{tab:engineering_scales} lists the prescribed scale
floors and the final predictor's engineering scales for the
component orderings in~\eqref{eq:measurement_vector}
and~\eqref{eq:control_relevant_vector}.
Each scale is the larger of its training-set
1st--99th percentile range and its floor.
The same fixed scales are used for validation and testing.

\begin{table}[!htbp]
\centering
\small
\caption{Engineering scale floors and final scales.
Displayed final scales are rounded.}
\label{tab:engineering_scales}
\begin{tabular}{crrrr}
\toprule
$i$ & $s_{y,i}^{\min}$ & $s_{y,i}$
    & $s_{q,i}^{\min}$ & $s_{q,i}$\\
\midrule
1 & $10^{-4}$ & $10^{-4}$ & 0.20 & 1.40273\\
2 & 1.00 & 8.02145 & 0.50 & 4.93817\\
3 & 0.10 & 0.654976 & $2\times10^{-5}$ & $1.093\times10^{-4}$\\
4 & 0.50 & 4.93817 & 5.00 & 39.5254\\
5 & 0.20 & 1.40273 & 1.00 & 8.12864\\
6 & 0.20 & 1.05817 & 0.50 & 0.50\\
7 & $10^{-4}$ & $10^{-4}$ & -- & --\\
8 & 0.50 & 0.50 & -- & --\\
9 & $2\times10^{-5}$ & $1.093\times10^{-4}$ & -- & --\\
\bottomrule
\end{tabular}
\end{table}

The scales have the units of their respective quantities:
$\mathrm{mol\,m^{-3}}$ for concentrations,
$\mathrm{mol\,min^{-1}}$ for permeated-hydrogen flow,
K for temperatures, and $\sqrt{\mathrm{Pa}}$ for the
minimum membrane driving force.
The output scales form
$\mathbf S_y=\operatorname{Diag}(s_{y,1},\ldots,s_{y,9})$;
the quantities $s_{q,i}$ normalize reconstruction and
prediction errors, while the final $\mathbf q$ map
returns physical units.

The auxiliary ridge regressions used in physical-state
selection add $\alpha\mathbf I_p$ to their normal matrix,
where
\begin{equation}
\mathbf G=\boldsymbol{\Phi}\boldsymbol{\Phi}^{\top},
\qquad
\alpha=\lambda\max\!\left\{
\frac{\operatorname{tr}(\mathbf G)}{p},1
\right\}+10^{-10}.
\end{equation}
Here, $\boldsymbol{\Phi}$ contains the regression features
as rows and training samples as columns, $p$ is its
number of rows, $\operatorname{tr}(\cdot)$ denotes the matrix trace. The coefficient is $\lambda=10^{-3}$ for reconstruction
from input-output histories and $\lambda=10^{-4}$ for
the auxiliary dynamic and output/operational-quantity
reconstruction models.

For the final reconstruction map, rows 4-6 of
$\mathbf C_q$ are fitted in engineering-scaled coordinates
using an unaveraged least-squares objective with a ridge
coefficient of $10^{-8}$, excluding the constant coefficient
from the penalty. The fitted map is then converted to
physical units.

\subsection{Proxy criterion for greedy wrapper selection}
\label{app:wrapper_proxy}

The proxy criterion is
\begin{equation}
J_{\mathrm{proxy}}(\mathcal S)
=
0.35E_{\mathrm{dyn},\mathcal S}^{\mathrm{proxy}}
+
0.25E_{y,\mathcal S}^{\mathrm{proxy}}
+
0.25E_{q,\mathcal S}^{\mathrm{proxy}}
+
0.15E_{\mathrm{rec},\mathcal S}.
\end{equation}
The superscript $\mathrm{proxy}$ identifies errors from auxiliary
models fitted on reduced training samples. These models retain
the regression features, scalings, error weights and ridge
regularization used for the full criterion, including the four
prediction horizons $\mathcal H=\{1,3,6,12\}$.
The reconstructability term reuses the validation errors
computed during screening.

Each reconstruction model and each horizon-specific predictor
uses 15,000 training samples, selected once and held fixed
across candidate subsets. Samples are concatenated in trajectory
order and drawn without replacement using MATLAB\textsuperscript{\textregistered}
\texttt{randperm} with the Twister generator: seed 452 for
reconstruction and seed $462+h$ for prediction horizon $h$.
The selected indices are sorted before fitting.
Both reconstruction models use the same sampled indices.

Proxy errors are evaluated on all available validation samples,
using every valid starting point for dynamic prediction.
For the full criterion, the models are refitted using all
available training samples. Dynamic validation then uses
starting points spaced three samples apart within each
trajectory, whereas reconstruction uses all validation.

\subsection{Validation variability and dimension selection}
\label{app:dimension_selection}

For each candidate dimension $n$, validation trajectory $j$
receives the score
\begin{equation}
J_j(n)
=
0.35E_{\mathrm{dyn},j}(n)
+
0.25E_{y,j}(n)
+
0.25E_{q,j}(n)
+
0.15E_{\mathrm{rec}}(n).
\end{equation}
The first three errors use the previously defined RMS
aggregations within each trajectory before combining criteria.
The reconstructability term is computed over the validation
set and is common to all trajectories.

For $N_{\mathrm v}=60$ validation trajectories, the
standard-error margin is
\begin{equation}
\mathrm{SE}(n)
=
\sqrt{
\frac{
\sum_{j=1}^{N_{\mathrm v}}
\left[J_j(n)-\overline J(n)\right]^2
}{
N_{\mathrm v}(N_{\mathrm v}-1)
}},
\qquad
\overline J(n)
=
\frac{1}{N_{\mathrm v}}
\sum_{j=1}^{N_{\mathrm v}}J_j(n).
\end{equation}
The selected dimension is
\begin{equation}
\begin{aligned}
n_r
&=
\min\left\{
n:
J_{\mathrm{val}}(n)
\leq
J_{\mathrm{val}}(n^\star)+\mathrm{SE}(n^\star)
\right\},
\\
n^\star
&=
\arg\min_n J_{\mathrm{val}}(n).
\end{aligned}
\end{equation}

The global criterion $J_{\mathrm{val}}$ pools squared errors
across trajectories before RMS aggregation and therefore
need not equal $\overline J$. Accordingly, $\mathrm{SE}$ is
used as a heuristic variability margin rather than as the
standard error of the pooled criterion.

\subsection{Closed-loop assessment protocol}
\label{app:closed_loop_protocol}

The ten scenarios V01-V10 in
Table~\ref{tab:mpc_validation} each last 180~s.
The plant starts from the nominal steady state.
Until MPC activation at 20~s, ethanol and water feeds
remain at $0.0021$ and $0.0099$~mol/min, respectively.
The KF and bias update operate from $t=0$, with
zero initial bias.

The initial standardized physical-state estimate is
zero (the training mean), except in V03, where its
components alternate between $+1$ and $-1$.
The lifted estimate is obtained by encoding this vector,
with initial prior covariance
\[
\mathbf P_{\mathrm{init}}
=
\mathbf J_\psi\mathbf J_\psi^\top
+10^{-8}\mathbf I_{38},
\]
where $\mathbf J_\psi\in\mathbb R^{38\times14}$ is
the dynamic-lifting Jacobian at that initial estimate.

Plant perturbations remain constant from $t=0$,
with nominal predictor and estimator parameters.
Table~\ref{tab:mpc_validation} lists the multipliers
applied to all kinetic pre-exponential factors,
the membrane-permeability pre-exponential factor
and the heat-transfer coefficient
(\texttt{kinf}, \texttt{pe0} and \texttt{U}, respectively).
Only V02 and V08 include measurement noise:
independent zero-mean Gaussian samples in all nine
outputs, with standard deviation $0.025$ in
engineering-scaled coordinates, or $0.025s_{y,i}$
in physical units. Each uses one MATLAB\textsuperscript{\textregistered}
\texttt{twister} realization, with seeds 5102 and
5108, respectively.

All reference profiles start at $0.22736$~mmol/min and change at 40, 90 and 140~s. The successive levels are $(0.24048,\,0.21862,\,0.23611)$ for A, $(0.24922,\,0.20769,\,0.24703)$ for B, and $(0.28838,\,0.24048,\,0.28838)$ for C, all in mmol/min. Relative tracking RMSE is
\begin{equation}
\mathrm{RMSE}_{\mathrm{rel}}[\%]
=
100\sqrt{
\frac{1}{N}
\sum_{k\in\mathcal K}
\left(
\frac{y_{9,k}^{\mathrm{FOM}}-y_{9,k}^{\mathrm{sp}}}
{y_{9,k}^{\mathrm{sp}}}
\right)^2
},
\label{eq:mpc_relative_tracking_rmse}
\end{equation}
where $\mathcal K$ contains the $N=71$ samples
from 40 to 180~s; all references are positive.
Mean $|e_{\mathrm{end}}|$ averages the absolute
mean engineering-scaled tracking errors over the
final 10~s of each of the three reference segments.
S/C activity reports the percentage of evaluated
control samples at its lower bound.
The illustrative runs in
Figs.~\ref{fig:mpc_nominal_tracking}
and~\ref{fig:mpc_mismatch} are reported separately.

\begin{table}[!htb]
\centering
\small
\caption{Closed-loop settings and results.
Multipliers follow kinetics/membrane/heat-transfer order.
V02 and V08 include noise; V03 perturbs estimator
initialization. Relative RMSE is defined
in~\eqref{eq:mpc_relative_tracking_rmse};
the remaining metrics are defined in the text.}
\label{tab:mpc_validation}
\resizebox{\columnwidth}{!}{%
\begin{tabular}{lccrrr}
\toprule
Case & Profile & Multipliers
& $\mathrm{RMSE}_{\mathrm{rel}}$ [\%]
& Mean $|e_{\mathrm{end}}|$ & S/C active [\%] \\
\midrule
V01 & A & $1/1/1$
& 4.49 & 0.002 & 0.0 \\
V02 & A & $1/1/1$
& 4.52 & 0.002 & 0.0 \\
V03 & A & $1/1/1$
& 4.42 & 0.002 & 0.0 \\
V04 & A & $0.9/1/1$
& 4.58 & 0.006 & 0.0 \\
V05 & A & $1/0.8/1$
& 7.66 & 0.118 & 54.3 \\
V06 & A & $1/1/0.9$
& 4.43 & 0.003 & 0.0 \\
V07 & A & $0.9/0.8/0.9$
& 7.66 & 0.118 & 54.3 \\
V08 & A & $0.9/0.8/0.9$
& 7.68 & 0.119 & 54.3 \\
V09 & B & $1/1/1$
& 9.25 & 0.003 & 0.0 \\
V10 & C & $1/0.8/1$
& 20.57 & 0.482 & 86.4 \\
\bottomrule
\end{tabular}%
}
\end{table}

\subsection{Closed-loop comparison with the nonlinear neural predictor}
\label{app:neural_closed_loop}

EDMD-DL MPC and neural NMPC use the nominal reference profile
of Fig.~\ref{fig:mpc_nominal_tracking}, identical horizons,
weights and constraints, and bias compensation.
Both are initialized from the true FOM-derived reduced
state at each sample, excluding estimation errors.
Neural NMPC uses \texttt{fmincon} with SQP and analytical
gradients.

\begin{figure}[!htb]
\centering
\includegraphics[width=\columnwidth]
{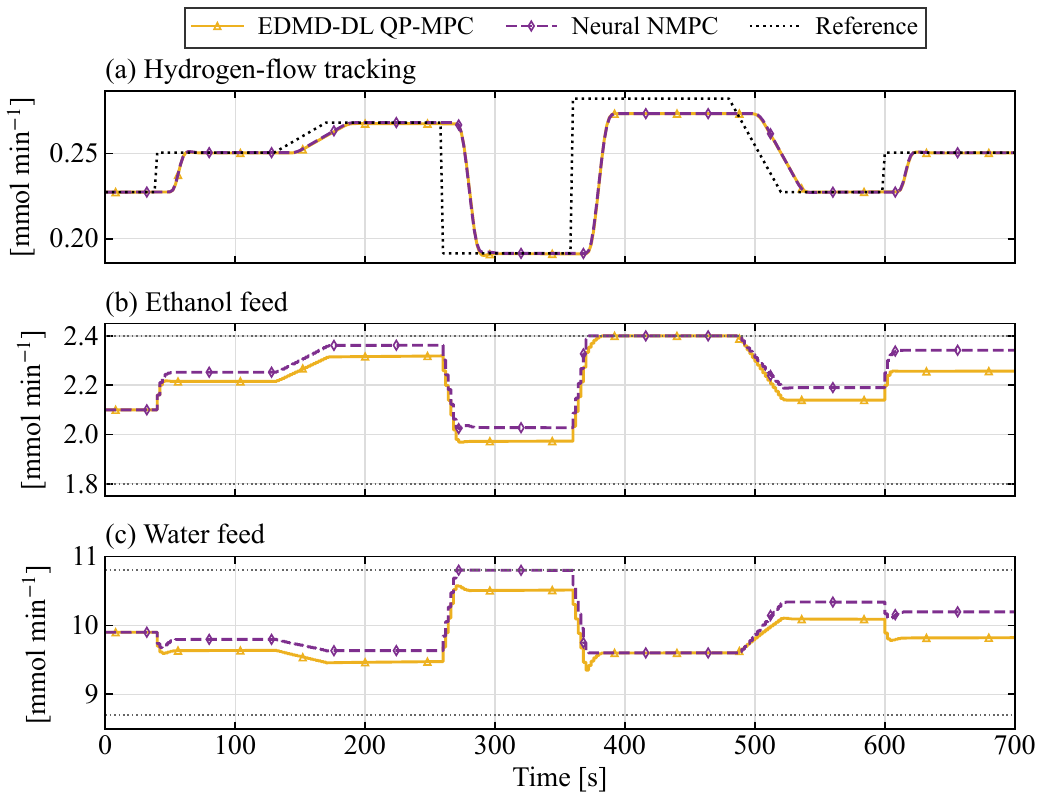}
\caption{EDMD-DL MPC and neural NMPC with FOM-derived
state initialization and bias compensation.}
\label{fig:neural_closed_loop}
\end{figure}

Figure~\ref{fig:neural_closed_loop} shows similar tracking:
relative RMSE is 9.234\% for EDMD-DL and 9.229\% for neural
NMPC. Three interleaved timing replays of 340 saved control
instants yield median times of 9.75 and 51.93~ms,
respectively, excluding FOM integration.
Both are well below the 2-s sampling interval, with
EDMD-DL approximately 5.3 times faster.

\section*{Declaration of generative AI and AI-assisted technologies in the manuscript preparation process}

During the preparation of this work, the author(s) used ChatGPT and Codex (OpenAI) to assist with language editing, manuscript
organization, and code review. The author(s) reviewed and edited the resulting content and take full responsibility for the content of the published article.

\bibliographystyle{elsarticle-harv}
\bibliography{Bibliography}

\end{document}